%% file: main_Hari2.tex
\documentclass[onecolumn,11pt,journal]{IEEEtran}%

\input{preamble.sty} 
\newcommand{\HD}[1]{\textcolor{black}{#1}}
\usepackage[normalem]{ulem}

\def\TITLE{The Fabric of Opinion: How Interdependent Attitudes Constrain Worldviews, Predict Behavior, and Evolve Over Time}
\title{\TITLE}
\def\EXTENDED{Supplementary\xspace}
\pgfplotsset{compat=1.17} 
\def\METHODS{Methods}
\def\EMB{$\theta$-diameter}

\def\authoraa{Hari Dahal}
\def\authora{David Young}
\def\authorb{James Evans}
\def\authorc{Ishanu Chattopadhyay}

\def\addressc{Division of Biomedical Informatics, University of Kentucky, Lexington, KY, USA}
\def\addresscc{Department of Computer Science, University of Kentucky, Lexington, KY, USA}
\def\addressb{Department of Sociology, University of Chicago, Chicago, IL USA}
\def\addressa{Department of Statistics, University of Chicago, Chicago, IL USA}

\author{
    \sffamily \fontsize{10}{12}\selectfont  
    \authoraa$^{1}$, \authora$^{2}$, \authorb$^{3}$  and \authorc$^{1,4\bigstar}$\\                                                                
    \vspace{10pt}                                                            
    \sffamily  \fontsize{10}{12}\selectfont                                         
    $^{2}$\addressa\\
    $^{3}$\addressb\\    $^{1}$\addressc\\  $^{4}$\addresscc\\                                                                
    \vskip 1em                                                                      
    $^\bigstar$To whom correspondence should be addressed: e-mail: \texttt{ishanu\_ch@uky.edu}.
}

\begin{document}
 
 \maketitle

\section*{Abstract}
 
{\bf \sffamily \fontsize{9}{10}\selectfont 
How tightly do people's opinions constrain one another across domains, and does this constraint structure evolve in ways that predict collective outcomes? We estimate the full web of interdependence among thousands of survey items---without pre-selecting which opinions should be related---from the General Social Survey (1972--2021; 6,209 items; $n=65{,}784$) and Eurobarometer (235 surveys; 3.98M participants). The resulting ``fabric'' of opinion interdependence is sufficiently structured that knowing only 20\% of a person's responses permits reliable reconstruction of the remaining 80\% for over 90\% of GSS and over 99\% of Eurobarometer respondents. The learned dependencies predict 2016 U.S.\ presidential vote choice (AUC up to $91\%$) and outperform demographics alone by 27\% on average across dozens of opinion targets. Over five decades, the interdependency fabric reveals that economic downturns precede the fragmentation of opinion space, which in turn precedes ideological separation, thereby providing an empirical characterization of how the collective opinion structure reorganizes under macroeconomic stress.
}

\section*{Introduction}

The idea that a society's contemporary opinions form a structured whole---a \emph{Zeitgeist}---is among the oldest intuitions in social thought. From Hegel's claim that the ``spirit of the age'' constrains what individuals can think within a given historical moment~\cite{hegel1807phenomenology}, to Mannheim's sociology of knowledge, which held that worldviews are not individual possessions but products of social position within a structured cultural field~\cite{mannheim1936ideology}, the notion that opinions cohere into interdependent systems has been a foundational premise of social theory. Yet the empirical study of opinion constraint has yielded paradoxical results.

Converse famously argued that most citizens lack ideologically coherent ``belief systems'': their opinions across domains appear nearly unconstrained, resembling random responses more than principled positions~\cite{converse1964nature}. This claim launched decades of debate. Zaller proposed that apparent constraint reflects elite cues received through correlated attention to politics~\cite{zaller1992nature}. Baldassarri and Gelman have shown that partisan sorting increases constraint among the politically engaged while leaving the remainder of the public largely unconstrained~\cite{baldassarri2008partisans}. DellaPosta, Shi, and Macy demonstrate that even arbitrary lifestyle preferences become correlated through network homophily and social influence~\cite{dellaposta2015liberals}. And more recently, Boutyline and Vaisey find that moral--cultural schemas organize attitudes in ways that cross-cut traditional left--right dimensions~\cite{boutyline2017belief}.

A recurring limitation of this literature is that constraint has been examined through \emph{small, pre-selected subsets} of survey items, typically 5--20 questions chosen to represent a hypothesized dimension. If the true interdependency structure is high-dimensional and cross-domain, then analyzing narrow windows will systematically underestimate the structure and yield contradictory results depending on which window is chosen. Consider, for example, how religious beliefs might constrain economic attitudes conditional on educational attainment, which itself depends on regional context---a chain no five-item battery can detect. This possibility is consistent with findings that constraint patterns vary dramatically across issue domains~\cite{dimaggio1996polarized} and with the argument that polarization itself is a family of distinct phenomena requiring distinct measures~\cite{bramson2017understanding,bramson2016disambiguation}.

Classical measures of opinion constraint, including correlations between issue pairs, factor loadings, and ideological consistency scores, capture pairwise or low-dimensional structure. But opinion interdependence is \emph{higher-order}. Knowing someone's view on abortion may only predict their view on gun control \emph{conditional on} their religious identification, which itself depends on education, region, and views on gender roles. The conditional structure is a recursive web, not a correlation matrix.

What has been missing is an approach that learns the \emph{full} fabric of opinion interdependencies across all items simultaneously, without pre-specifying which opinions should be related, and that can be validated by testing whether the learned structure actually predicts unobserved responses. If constraint is as weak as the Converse tradition suggests, such an approach should fail to reconstruct masked opinions. If instead opinions genuinely constrain one another across domains and if the Zeitgeist is a real, empirically recoverable structure, then reconstruction should succeed, and the form of those constraints should be informative about the organization of cultural and political life.

Surveys like the General Social Survey (GSS) and Eurobarometer record thousands of items per wave, but individual response vectors are sparse and heterogeneous. Existing approaches fall short in one of three ways. Factor analysis, item response theory, and structural equation models~\cite{bollen1989sem,lord1980irt,bartholomew2011lvm} impose low-dimensional latent structure that discards the cross-domain, higher-order dependencies where much of the constraint may reside. A two-factor model cannot capture the conditional structure where abortion attitudes predict gun views \emph{only through} the mediating pathway of religious identification. Topic-specific indices, such as feeling thermometers, issue constraint scales, and {American national election studies (ANES)} ideology measures, embed researcher assumptions about which items should cohere. The proliferation of polarization measures reflects this limitation~\cite{fiorina2008political,iyengar2012affect,mason2015disrespectfully,bramson2016disambiguation}. And while imputation methods such as multiple imputation by chained equations (MICE)~\cite{vanbuuren2011mice}, Amelia~\cite{honaker2011amelia}, and matrix factorization~\cite{sengupta2023sparse} can handle missing data, these approaches typically serve inference rather than treating the learned dependency structure itself as the object of substantive interest. Matrix factorization, for instance, projects respondents and items into a shared low-dimensional space where proximity predicts responses, but the resulting latent factors are not directly interpretable as conditional dependency chains between specific opinion items, and the framework does not yield a time-varying dependency network~\cite{sengupta2023sparse}.

Meanwhile, recent work using large language models (LLMs) to simulate survey respondents~\cite{argyle2023out,bisbee2024synthetic} imposes linguistic and semantic priors from training corpora, producing either excessive homogeneity~\cite{zhang2025generative} or injecting spurious perspectives of unknown provenance from training text~\cite{kozlowski2025simulating,boelaert2025machine}. These approaches generate plausible-sounding but empirically unvalidated opinion configurations and cannot discover the non-obvious cross-domain dependencies that emerge from observed response patterns alone.

Here, we learn the complete fabric of opinion interdependencies directly from survey data. For each survey wave, we construct a model in which each item's response distribution is conditional on all other items, with these conditional models mutually constrained into a coherent probabilistic structure via a recursive forest of conditional inference trees {(CITs)}~\cite{Sard-Espinosa:2017:CIT:3108944.3109065,sizemore2024digital,hothorn2006unbiased}. This approach makes no dimensionality assumptions and yields an interpretable, time-varying dependency network among survey items. It provides three capabilities that directly address the open questions above:

First, \emph{reconstruction of individual worldviews from partial observations}. By masking 80\% of responses and testing whether the learned structure can recover them, we obtain a direct, falsifiable test of how much information the interdependency fabric contains---and thus an empirical answer to the Converse question at unprecedented scale.

Second, \emph{an intrinsic notion of proximity between worldviews} that arises from the learned dependencies rather than from researcher-specified axes. Two worldviews are ``close'' when the conditional distributions they induce across items are similar---when the fabric of dependencies treats them as interchangeable.

Third, \emph{time-varying characterization of how the constraint structure evolves}, enabling detection of periods when opinion space fragments, separates, or reorganizes, then relating these structural shifts to external conditions.

We validate at scale on the GSS (1972--2021; 31.7M responses across 6,209 items; $n=65{,}784$) and Eurobarometer (235 surveys through 2022; 3.98M participants). We show that the fabric is sufficiently structured to reconstruct individual worldviews with high fidelity, to predict consequential behavior (2016 U.S.\ vote choice at AUC$>$90\%), and to detect consistent structural shifts---fragmentation preceding separation, with economic downturns as leading indicators---that provide an empirical characterization of how the collective opinion structure deforms over half a century.

\ifFIGS
\begin{figure*}[t]

\centering

  \tikzexternalenable
  \tikzsetnextfilename{scheme}

  \centering
   \iftikzX 
   \input{Figures/scheme.tex}
    \else \includegraphics[width=.85\textwidth]{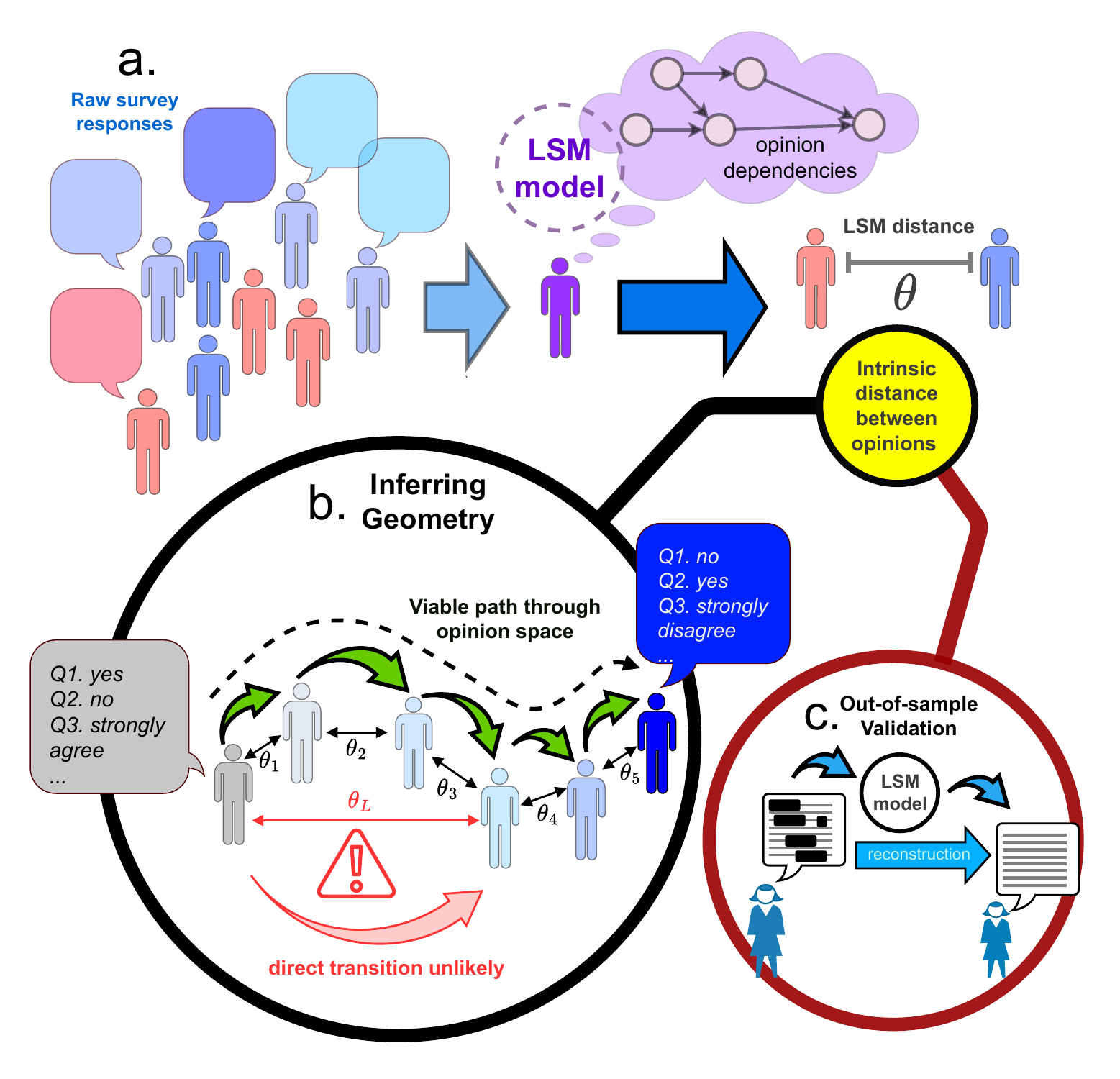}
  \fi

\vspace{-12pt}

\captionN{\textbf{Conceptual overview.}
Raw survey responses are used to learn a recursive conditional model~\cite{sizemore2024digital} that captures the dependency structure among opinions and related variables.
This structure induces an intrinsic distance $\theta$ between worldviews: transitions between worldviews separated by small $\theta$ are exponentially more likely than those separated by large $\theta$. Panel \textbf{b} illustrates how the collection of feasible paths composed of small $\theta$-steps between opinion configurations characterizes the geometry of the space. Panel \textbf{c} illustrates out-of-sample validation: by masking responses and reconstructing them using the learned model, we directly test whether the induced geometry captures real dependency patterns across individuals, survey waves, and datasets.}
\label{figscheme}

\end{figure*} 
\else
\refstepcounter{figure}\label{figscheme}
\fi

Factor models assume that a small number of latent dimensions generate all observed correlations. This is powerful for imputation, but the latent factors are not directly interpretable as conditional dependency chains between specific opinion items, and the approach does not yield an item-level dependency network that can be tracked over time. Our recursive conditional forest preserves the full conditional structure. Each item has its own tree using other items as predictors, and these trees are mutually constrained because each predictor item has its own tree in turn. The ``fabric'' is the totality of these conditional models.

\paragraph*{The model} For each survey wave, and for each survey item, we learn how its response distribution depends on responses to all other items, using {CITs} that handle mixed variable types and control for multiple testing. Because items that serve as predictors in one CIT have their own CITs, the result is a mutually constrained \emph{recursive forest} that defines a coherent probability model over partially observed opinion vectors for that time period (see \METHODS). This approach makes no dimensionality assumptions. Unlike factor models or matrix factorization, we do not project into a low-dimensional space. It handles heterogeneous data natively---categorical, ordinal, and numerical variables coexist without requiring separate loss functions. And it yields an interpretable dependency network: if the CIT for variable $A$ uses variable $B$ as a predictor, we infer the directed dependency $B \rightarrow A$. The collection of all such dependencies forms a time-specific network (Fig.~\ref{figqgraph}).

\paragraph*{Distance as a consequence of the fabric} Once we have the full conditional structure, a natural notion of proximity follows: two worldviews are close when their response patterns induce similar conditional distributions across items, formalized via the expected Jensen--Shannon divergence (see \METHODS). 

A key property is that this distance is \emph{time-specific}: because the dependency fabric changes across survey waves, proximity between worldviews is relative to context, not absolute. The same pair of opinion vectors can become more or less ``close'' as the surrounding distribution evolves. This is formally analogous to an intrinsic path metric in differential geometry, where distances emerge from local structure rather than external coordinates~\cite{riemann1868hypotheses}. The insight for social science is substantive: the constraint structure is itself the object of interest, not merely a tool for measurement.

\input{figuresandtables}

\section*{Results}

\paragraph*{Data sources}
We analyze two long-running, large-scale survey programs. The General Social Survey (GSS) provides a longitudinal record of opinions on socially relevant topics in the United States from 1972--2021, comprising $31{,}670{,}949$ item-level responses across $6{,}209$ unique query items from $n=65{,}784$ respondents. To assess generality across socio-political contexts, we replicate key analyses in Eurobarometer, the official polling instrument used by European Union institutions to monitor public opinion across Europe. Eurobarometer is conducted approximately every six months, sampling roughly $1{,}000$ citizens per EU country per wave. We analyze $235$ publicly accessible Eurobarometer surveys (through July 2022), totaling $3{,}980{,}244$ participants with $>500$ questions per survey (\EXTENDED Table~\ref{tabchar}).

\paragraph*{The interdependency fabric reveals dense, evolving cross-domain structure}
We construct the opinion dependency model by learning the joint conditional structure of survey responses within each year or survey wave. Figure~\ref{figqnet0} illustrates the construction for the 2018 GSS. For each survey item, we estimate a {CIT} that predicts its response distribution from responses to all other items (Fig.~\ref{figqnet0}\textbf{b--c}). Because items used as predictors in one CIT have their own CITs, the result is an interdependent forest: the \textbf{prayer} tree uses \textbf{fefam} as a feature, and the \textbf{fefam} tree uses \textbf{hubbywrk}, \textbf{fepresch}, and \textbf{relgeneq}---variables that themselves depend on still other items. This construction naturally surfaces dependencies: if the CIT for variable $A$ uses variable $B$ as a predictor, we infer $B \rightarrow A$.

Panel~\textbf{a} of Fig.~\ref{figqnet0} shows closed shortest-path circuits among GSS variables, revealing that social, political, demographic, and educational attitudes are linked through multiple, overlapping, and non-obvious pathways that emerge from the learned joint structure. Repeating this construction across all items produces a mutually constrained recursive forest that defines a coherent probability model over partially observed opinion vectors for that period (Fig.~\ref{figqgraph}).

A striking finding is that the \emph{organizing logic of American opinion has changed over time}. In the 1970s and 1980s, high-influence items (those with highest out-degree in the dependency network) were predominantly demographic and social. By the 2010s and 2020s, religious beliefs and political identities dominate the dependency structure (Fig.~\ref{figqgraph}\textbf{b}). The variables that most constrain other opinions have shifted from social position to ideological identification, a finding about how the Zeitgeist reorganizes that emerges from the learned structure rather than from any prior assumption about which domains should matter.

\paragraph*{The fabric reconstructs individual worldviews from sparse observations}
To test whether the learned structure contains genuine information about individual worldviews, we randomly mask 80\% of responses within a pre-defined set of GSS items (Table~\ref{tabpolarvec}) for held-out participants not used to train the model. We then impute the masked coordinates using the contemporaneous dependency model. We define the pre-reconstruction distortion as $e_{\mathrm{pre}}=\theta(x, x_{\mathrm{mask}})$ and the post-reconstruction distortion as $e_{\mathrm{post}}=\theta(x, x_{\mathrm{recon}})$, where $x$ is the uncensored response vector.

This is a direct empirical test of the Converse question: if opinions were largely idiosyncratic, reconstruction from 20\% of responses would be impossible. The results are unambiguous. Reconstruction improves upon the censored version for $>90.1\%$ of out-of-sample GSS respondents (Fig.~\ref{figrecon}\textbf{a--b}). The mean ratio $100\cdot e_{\mathrm{post}}/e_{\mathrm{pre}}$ is 45.1, corresponding to a mean distortion reduction of 54.9\%. Selected examples of exact response reconstructions are shown in \EXTENDED Tables~\ref{tabrecon20180}--\ref{tabreconbad2008B2}.

The failure cases are substantively informative. For left- and right-fringe respondents (absolute ideology index $>0.7$; \METHODS, Definition~\ref{defido}), the distortion fails to decrease for roughly 12\% of samples, compared to 9.9\% overall. These are respondents whose opinion configurations are sufficiently rare that the contemporaneous fabric provides less constraint---precisely what one would expect if the fabric captures the mainstream structure of opinion interdependencies, with diminishing constraint for configurations that deviate substantially from common patterns.

\paragraph*{Learned dependencies predict consequential behavior}
As an independent validation that the learned structure encodes consequential information, we test the prediction of voting choice in the 2016 U.S.\ Presidential election (GSS item \texttt{PRES16}). We consider (i) direct reconstruction of the masked \texttt{PRES16} response and (ii) prediction using a compact, model-identified subset of opinion coordinates (race- and gender-related items; \EXTENDED Table~\ref{tabpres16}) as features in a standard classifier. We obtain out-of-sample AUCs exceeding 84\% and 91\%, respectively, substantially outperforming standard ML baselines trained on raw responses (random forest: 70\%; gradient boosting: 74\%; Fig.~\ref{figrecon}\textbf{c--e}).

The discovery that race- and gender-related opinion coordinates are maximally discriminative for 2016 voting is itself a substantive finding about what organized political behavior in that election---consistent with post-hoc accounts by Schaffner, MacWilliams, and Nteta~\cite{schaffner2018understanding} and Sides, Tesler, and Vavreck~\cite{sides2018identity}, but derived here from the learned dependency structure rather than from researcher intuition. Panel~\textbf{e} of Fig.~\ref{figrecon} illustrates two shortest-path cycles involving \texttt{PRES16}, showing how the voting decision is linked to social, political, educational, and religious beliefs through multiple dependency chains.

\paragraph*{The fabric constrains beyond demographics}
We next demonstrate that this predictability is not explained by demographics alone. Figure~\ref{figdemographic}\textbf{a} compares normalized feature importances in random-forest classifiers using standard demographic covariates together with a small set of model-derived scalar predictors. For each target item $j$ we include (i) a topic-specific \emph{opinion} predictor, defined as the model-implied probability of the most common response for item $j$ conditional on the individual's remaining observed responses, and (ii) two \emph{pole-distance} features $\theta_{\text{left}}(x)$ and $\theta_{\text{right}}(x)$, defined as the $\theta$ distances from the respondent's response vector to fixed left- and right-leaning reference pole vectors constructed from Table~\ref{tabpolarvec} (see \METHODS, Pole-distance features).

Across the displayed outcomes (\texttt{abany, grass, gunlaw, reliten, pray, taxrich, conlabor}), the model-derived predictors, and in particular the \texttt{opinion} feature, are consistently among the most influential features, and this dominance persists in the aggregated averages (rightmost subpanel of Fig.~\ref{figdemographic}\textbf{a}). Augmenting demographics with the model-derived predictors yields systematic performance gains (Fig.~\ref{figdemographic}\textbf{b--c}). On average, out-of-sample accuracy increases from 57.9\% using demographics alone to 73.5\% when the model-derived predictors are included representing a 26.9\% gain (Fig.~\ref{figdemographic}\textbf{f}).

This addresses a longstanding debate directly~\cite{baldassarri2008partisans}: the opinion fabric captures constraint that is irreducible to demographic sorting. Opinions constrain other opinions in ways that go substantailly beyond what social position can explain.

\paragraph*{The evolving geometry of opinion space}
The information-theoretic structure of $\theta$ (see \METHODS) enables efficient computation of interpretable \emph{deformation modes} of the opinion manifold. This is not a design choice but the metric naturally implied by our learned dependencies. Rather than measuring polarization through pre-selected items, we characterize deformation of the constraint structure itself over time. We compute two kinds of summaries.

\emph{Separation} captures how far apart common worldview configurations are. We report (1) \emph{average polar separation}, obtained by sampling 50 items and constructing two synthetic opinion vectors from the two most common responses, then measuring their $\theta$-distance, an item-agnostic construction that reduces dependence on researcher-specified axes; and (2) \emph{\EMB}, the maximum observed pairwise $\theta$-distance within a given year. As an interpretability check, we also construct semantically defined liberal and conservative poles from Table~\ref{tabpolarvec}; the resulting time series closely tracks the random-pole statistic (Spearman $\rho=0.84$; Fig.~\ref{figpolplot}\textbf{a}).

\emph{Fragmentation} captures how many internally coherent opinion clusters exist and how far apart they are (Fig.~\ref{figpolplot}\textbf{b}; \EXTENDED Fig.~\ref{figembedplot}). Together, these measures distinguish global spreading of the geometry from partitioning into multiple distinct groupings.

A central finding is that separation and fragmentation are \emph{temporally distinct} deformation modes. Fragmentation measures attain their minimum between approximately 1996--2000. Separation measures bottom out around 2004 (Fig.~\ref{figpolplot}\textbf{a--b}). In generalized linear models selected by BIC/AIC, Gross National Product (GNP) is the only significant predictor of fragmentation measures, whereas separation-oriented measures are associated with GNP as well as prior fragmentation and GOP Senate representation (Fig.~\ref{figpolplot}\textbf{d}). Granger-causality analyses~\cite{granger1969investigating} are consistent with a predictive ordering: economic variation (GNP) precedes fragmentation, which in turn precedes separation (Fig.~\ref{figpolplot}\textbf{e}; $p<.01$). The corresponding correlation structure places economic covariates as a mediating bridge between clusters of deformation summaries (Fig.~\ref{figpolplot}\textbf{f}).

This temporal ordering of economic stress $\rightarrow$ fragmentation $\rightarrow$ separation suggests a structural pathway. Economic downturns loosen dependencies in the fabric, enabling reorganization along new axes and potentially creating novel opportunities for ideological entrepreneurs, which ultimately manifests as increased ideological separation. This is consistent with accounts linking polarization to inequality and economic decline~\cite{stewart2020polarization} and with cross-national analyses~\cite{gidron2020american,wagner2021affective}, but the mechanism here appears structural: economic stress changes the \emph{constraint structure}, which reshapes what worldview configurations are feasible.

\paragraph*{Replication in European opinion}
These findings replicate in Eurobarometer (Fig.~\ref{figeuropol}). The learned dependency models are at least as predictive as those from the GSS: for partially masked (80\% mask on all items) out-of-sample response vectors, the mean post-reconstruction distortion is reduced to 39.1\% of the masking-induced deviation, and reconstruction improves for $>$99.5\% of participants (Fig.~\ref{figeuropol}\textbf{c}). As a complementary item-level check, we predict responses to a fixed masked item (EU image: ``very positive,'' ``very negative,'' or ``neutral'') with 76.9\% three-way accuracy, compared with $\sim$33\% for a random predictor (Fig.~\ref{figeuropol}\textbf{d}).

The timing and character of deformation differ in Europe. \EMB{} increases sharply after 2013 (Fig.~\ref{figeuropol}\textbf{a}), consistent with major EU-wide disruptions including austerity-linked realignment and the salience of Brexit~\cite{ford2017britain}. As in the U.S.\ analyses, European economic indicators (GDP/GNI) exhibit statistically significant predictive associations with deformation dynamics (Fig.~\ref{figeuropol}\textbf{b}; $p<.01$).

\section*{\METHODS}
We briefly sketch our methods, with details in Supplementary \METHODS.

\subsection*{Processing framework}
For a fixed survey wave/year, let $\mathcal{I}$ index the administered items. Each respondent is represented as a partially observed opinion vector
$
x = (x_i)_{i\in\mathcal{I}},
$
where each coordinate $x_i$ takes values in an item-specific alphabet $\Sigma_i$ (categorical/ordinal bins or discretized numerical values as appropriate), and missingness is allowed. We write $x_{-i}$ for the restriction of $x$ to $\mathcal{I}\setminus\{i\}$, and let $\mathcal{D}(\Sigma_i)$ denote the set of probability distributions over $\Sigma_i$.

\subsection*{Opinion dependency model}
For each time-slice (e.g., a survey year) defining a population $P$, we fit a recursive conditional model as a coupled collection of itemwise conditional models using CITs. Concretely, for each item $i\in\mathcal{I}$ we learn a predictor
\[
\Phi_i^{P}: \prod_{j\neq i}\Sigma_j \;\rightarrow\; \mathcal{D}(\Sigma_i),
\]
so that $\Phi_i^{P}(x_{-i})$ estimates the conditional response distribution for item $i$ given the remaining responses. The full model is the family
$
\Phi^{P}=\{\Phi_i^{P}\}_{i\in\mathcal{I}}.
$
Because items that appear as predictors in one conditional model have their own conditional models, $\Phi^P$ defines a mutually constrained \emph{recursive forest} that captures cross-cutting dependencies among survey items and yields a year-specific probabilistic representation of feasible opinion configurations. Practical estimation, handling of heterogeneous item types, and conditions for joint compatibility (including the approximation used when exact compatibility is not guaranteed) are described in the Supplementary Methods.

\subsection*{Conditional generation and imputation}
Given a partially observed vector $x$, the model $\Phi^{P}$ supports conditional generation by sampling missing coordinates from the learned conditionals. Operationally, we iteratively sample missing $x_i$ from $\Phi_i^{P}(x_{-i})$, updating the partially observed state until completion. This yields imputations consistent with the contemporaneous dependency structure and also allows sampling of valid synthetic opinion vectors from the year-specific model. Details of the sampler, initialization, and convergence diagnostics are provided in the Supplementary Methods.

\subsection*{The dependency-induced metric between opinion vectors}
The model induces an intrinsic, population-indexed notion of proximity between opinion vectors by comparing the conditional distributions they imply. Given vectors $x$ and $y$ that may come from populations $P$ and $Q$ (with models $\Phi^P,\Phi^Q$), we define the \emph{dependency-induced metric}
\[
\theta_{P,Q}(x,y) \triangleq \mathbf{E}_{i\in\mathcal{I}}
\left[
\J^{1/2}\!\left(\Phi_i^P(x_{-i}),\,\Phi_i^Q(y_{-i})\right)
\right],
\]
where $\J(\cdot,\cdot)$ is the Jensen--Shannon divergence~\cite{manning1999foundations}. When $P=Q$ we write $\theta_P(x,y)\equiv \theta_{P,P}(x,y)$.
 
This $\theta$ is a \emph{pseudo-metric}: distinct vectors may have $\theta_{P,Q}(x,y)=0$ if they induce identical conditional response distributions under the corresponding models. This is desirable because socially irrelevant perturbations, those that do not change the induced conditional structure, are treated as distance-zero. We use the square-root form because $\J^{1/2}$ is a metric on distributions and yields well-behaved additivity along sequences of small changes (bounds and proofs in Supplementary Methods).

\subsection*{Geometric and probabilistic interpretation}
The defining feature of $\theta$ is that it is \emph{time-specific} (through $\Phi^P$): for fixed $x,y$, $\theta_P(x,y)$ can change across survey years as the population-level dependency structure changes. Intuitively, $\theta$ is small when $x$ and $y$ differ only along locally permissible directions, as when their differences resemble typical stochastic variation under the contemporaneous joint structure, and large when moving from one configuration to the other would require coordinated changes across multiple dependent attitudes.

Formally, under standard compatibility conditions, the recursive family $\Phi^{P}$ is consistent with (or approximates) a joint distribution over responses, enabling a transition interpretation of the induced geometry. In particular, we show in Supplementary Methods that $\theta_P(x,y)$ scales with a negative log transition likelihood under the contemporaneous model:
\[
\theta_P(x,y) \;\propto\; -\log \Pr_P(x \rightarrow y),
\]
where $\Pr_P(x \rightarrow y)$ denotes the probability of an otherwise ``spontaneous'' perturbation from $x$ to $y$ under the year-specific opinion distribution. This makes $\theta$ simultaneously geometric and dynamical: it quantifies cultural proximity by quantifying the plausibility of change within the feasible opinion manifold.

\subsection*{Deformation summaries and pole constructions}
To summarize time-varying separation in the opinion geometry induced by $\theta_P(\cdot,\cdot)$, we compare distances between representative vectors.

First, for interpretability we construct semantically meaningful liberal and conservative poles from questionnaire items (Table~\ref{tabpolarvec}). Because such semantic constructions necessarily involve design choices, we treat these poles as a reference axis for interpretation rather than the primary estimator of separation.

Second, to reduce sensitivity to these choices, we define \emph{random poles} and the associated \emph{average polar separation}. Concretely, we sample $m=50$ items and, for each sampled item, select the two most frequent response categories in the contemporaneous data; we then assign one to each of two synthetic anchor vectors, duplicating the modal response when the runner-up frequency is below 10\%. The year-specific separation summary is the distance between these two random anchors, $\theta_P(\text{pole}_1,\text{pole}_2)$, averaged over repeated random draws (details in Supplementary Methods).

\section*{Discussion}

\subsection*{What the fabric reveals about opinion constraint and the Zeitgeist}
The central empirical finding of this work is that mass opinions are far more structured than pairwise analyses have indicated. When the \emph{full} conditional dependency structure is learned across thousands of items, without pre-selecting which opinions should be related, it is sufficiently organized that knowing 20\% of a person's responses permits reliable reconstruction of the remaining 80\% for the large majority of respondents. This reconciles apparently contradictory findings in the Converse tradition~\cite{converse1964nature}: studies using small item sets encounter variable constraints because they sample narrow windows into a high-dimensional structure.

The concept of a Zeitgeist, a structured, historically specific configuration of opinion interdependencies, receives empirical support at this scale. The fabric is not static: its composition shifts over decades, from demographic to ideological organization, and its geometry deforms in response to economic and political conditions. This connects to Mannheim's sociology of knowledge~\cite{mannheim1936ideology}, Bourdieu's analysis of how cultural fields organize dispositions~\cite{bourdieu1984distinction}, and Swidler's ``toolkit'' theory of culture~\cite{swidler1986culture}, but provides an empirical operationalization that these traditions lacked. The fabric is a falsifiable object: its fidelity is assessed by its ability to recover unseen portions of real response vectors, not by its agreement with prior theoretical commitments.

\subsection*{Constraint as a social force}
The reconstruction results imply that individuals are, in a statistical sense, \emph{held in place} by the contemporaneous opinion distribution. When the fabric is tight and interdependencies are strong, worldviews are highly predictable from sparse observations. When it loosens, individuals have more degrees of freedom. This is consistent with Vaisey and Lizardo's dual-process model, where deeply held moral dispositions constrain surface-level opinion expression~\cite{vaisey2016cultural,lizardo2017improving}, and to DiMaggio's argument that culture operates through cognitive schemas that make some combinations of attitudes easy and others difficult~\cite{dimaggio1997culture}.

Critically, the fabric captures constraint that is irreducible to demographic sorting. The 27\% average gain in prediction accuracy from adding model-derived features to demographic predictors (Fig.~\ref{figdemographic}) addresses the Baldassarri--Gelman debate directly~\cite{baldassarri2008partisans}: opinion alignment reflects genuine cross-domain constraint beyond what social position alone can explain. The finding also bears on the ``culture war'' hypothesis, but the fabric provides a higher-resolution picture than prior approaches, because it captures the \emph{full conditional structure} rather than pairwise correlations~\cite{dimaggio1996polarized,mouw2001culture,heltzel2020polarization}.

\subsection*{Predicting collective change from structural instability}
The temporal results suggest that changes in the constraint structure, particularly fragmentation, are leading indicators of ideological separation. This reframes polarization~\cite{bramson2017understanding,bramson2016disambiguation} not as an outcome to be measured along a pre-specified axis but as a \emph{deformation mode of the opinion fabric}, predictable from properties of the fabric itself.

The temporal ordering, from economic stress to fragmentation, which in turn precedes separation, is consistent with Stewart, McCarty, and Bryson's finding linking polarization to inequality and economic decline~\cite{stewart2020polarization} and with cross-national analyses~\cite{gidron2020american,wagner2021affective}. But the mechanism here is structural rather than attitudinal. Economic stress changes the \emph{constraint structure}, which then reshapes what worldview configurations are feasible and how far apart they can become. This has implications for democratic stability~\cite{bonikowski2017ethno,levitsky2018democracies}. Regimes in which bridging between worldviews becomes increasingly improbable can be detected through the fabric before they manifest as overt polarization along familiar ideological axes.

\subsection*{Methodological implications}
The approach complements existing imputation methods rather than replacing them. For researchers whose primary goal is imputing missing values to recover coefficient estimates in downstream regressions, MICE~\cite{vanbuuren2011mice} and matrix factorization~\cite{sengupta2023sparse} remain appropriate tools with well-characterized statistical properties. Matrix factorization, for example, is also robust to high sparsity and excels at reconstructing Boolean and categorical data~\cite{sengupta2023sparse}, advantages it shares, at a conceptual level, with the present approach, since both simultaneously exploit dependencies among respondents and among items.

The key distinction is in what the methods are designed to reveal. Matrix factorization yields optimal low-rank reconstructions. Our recursive conditional model yields an \emph{interpretable dependency network} whose structure is itself the object of substantive interest. The dependency network can be tracked over time, its organizing variables identified, and its deformation modes characterized. These capabilities look beyond imputation to provide a window into the evolving architecture of collective opinion.

The approach also opens the door to adaptive survey design: if 20\% of responses reliably reconstruct the rest, surveys can be dramatically shortened while maintaining coverage---a strategy actively explored in recommendation-system research~\cite{sengupta2023sparse} with clear applications to survey methodology in an era of vanishing response rates.

\subsection*{Limitations}
The models inferred here are defined relative to a fixed survey instrument and contemporaneous population context, so their generative scope is limited to the joint distribution over observed items. The models support reconstruction and conditional sampling of partially observed responses, but do not generate opinions outside the measurement system. Changes in survey wording or design can induce apparent geometric change that reflects measurement variation rather than substantive opinion dynamics.

Because the geometry is learned relative to a time-specific population distribution, distances are not naturally comparable across survey waves at the level of individual trajectories. We accordingly interpret change through deformation summaries of the population geometry rather than through absolute longitudinal distances. While the inferred geometry characterizes statistically feasible configurations and coordinated transitions, it does not identify causal mechanisms of belief formation or change. Associations with external covariates are observational and complementary to mechanistic and interpretive accounts. The approach requires substantial sample sizes per wave and is not suited to small-$N$ qualitative research contexts.

\subsection*{Conclusion}
We show that large-scale surveys admit validated models of opinion interdependence whose primary empirical output is a time-resolved characterization of the fabric of constraint among attitudes. By learning high-dimensional dependencies directly from data and validating them through out-of-sample reconstruction, this framework provides an operational test of the Converse question and decisively answers it in favor of structured constraints.

Within this fabric, societal change appears as an interpretable deformation of feasible opinion configurations rather than as movement along a single predefined axis. The Zeitgeist, long a metaphor, becomes a falsifiable empirical object: a time-specific constraint structure that holds individuals in place, evolves under economic and political pressure, and whose instabilities predict where the collective opinion space will fracture next.

\section*{Data \& Software Availability}
The GSS database is publicly accessible. The complete implementation for the \LSM  architecture is available under a permissive license at \url{https://pypi.org/project/quasinet/}, with complete instructions for installation in any Python 3.x environment. The inferred \LSM{s}  are available at \url{https://zenodo.org/record/5781768/}.

\section*{Acknowledgment}
This work is funded in part by Defense Advanced Research Projects Agency (Project Nos. W911NF2010302, HR00111820006 and the MAGICS program under HR0011-26-3-E016). The claims made in this study  do not necessarily reflect the position or the policy of the sponsors and no official endorsement should be inferred.

\bibliographystyle{naturemag}
\bibliography{qnet,creed,cognet2}

\clearpage
\onecolumn

\textbf{\LARGE Supplementary Material}
 
\section*{Supplementary Methods}

\allowdisplaybreaks{

\subsection*{Data Sources}
Our data comprises the complete GSS database procured from the National Opinion Research Center (NORC) at the University of Chicago.
The survey sampled $>65K$ US residents over nearly half a century. We use 80\% of the data for training, and the rest for out-of-sample validation. Data for the putative economic and political factors are obtained from the United States Census Bureau. We corroborate these patterns with Eurobarometer, the polling instrument used by the European Parliament, European Commission and other EU institutions and agencies to monitor the state of European public opinion. The survey sampled $3,980,244$ participants over 235 surveys.

\subsection*{Basic Definitions and Notation}

\begin{defn}[Item Set]
  Let $\I$ be a finite set of questions (items) asked to a population of respondents. We call this the \textit{item set}.  Each item response can be either categorical, ordinal or real valued. The
  range of each item $i \in \I$ is denoted as $\Sigma_i$. 
\end{defn}%
Note that each respondent can be imagined to produce a single data point in a very high dimensional space, $e.g.$ if there are 6000 items, then each set of $\leqq 6000$ responses from an individual is a point in a $6000$ dimensional space. More importantly, these items are not independent, and have non-trivial, and often surprising and counter-intuitive dependencies, which cannot be anticipated or modeled a priori.  We can think of $\I$ as the index set of a set of random variables, $i.e.$, the item $i \in \I$ indexes a random variable $X_i$ taking values in $\Sigma_i$. Because these random variables are not independent, our task here is to infer their dependencies.
\begin{defn}[Response Set or Sample]
  Given an item set $\I$, a response set or a sample is a set of responses to a subset of  items in $\I$ from a specific   individual. We allow partial responses, $i.e.$., a response set can only contain responses to any subset of $\I$.
\end{defn}%
\begin{defn}[Opinion Dependency Model $\Phi^P$]
  The construction of the recursive decision forest, as a collection of {CITs} may be summarized as: If we have $n$ questions/topics $ X_1, \cdots , X_n$, 
and we have a subject responding with $ x_{-i}\triangleq \{ x_1, \cdots, x_{i-1},x_{i+1},\cdots, x_{n-1},x_n \}$,  then the distribution of responses to question $X_i$ is given by $\Phi_i:\prod_{j \neq i} \Sigma_j \rightarrow \mathcal{D}(\Sigma_i)$  where $\mathcal{D}(\Sigma_i)$  is the set of all possible distributions over the set of all possible responses $\Sigma_i$. $\Phi^P$ is the collection of all such decision trees computed on $\I$ for participant population $P$.
\end{defn}
In this study we use {CITs}, to infer the component decision trees in our model.  In contrast to decision tree construction algorithms that perform univariate splits and use information measures such as the Gini coefficient to select covariates, {CITs} use multiple significance tests at each split to resist overfitting.
\begin{defn}[Distance between Opinion Vectors]\label{defqdistance}
For two opinion vectors $x,y$, our distance  is defined as:
\cgathers{
  {\theta_{P,Q}(x,y) \triangleq \mathbf{E}_i \left ( \J^{\frac{1}{2}} \left (\Phi_i^P(x_{-i}) , \Phi_i^Q(y_{-i})\right ) \right )}\\\textrm{where $P,Q$ are possibly two distinct populations }\textrm{with distinct models, such that }\\
x \in P, y \in Q \textrm{ and } \J(\cdot,\cdot) \textrm{ is the Jensen-Shannon (JS) divergence~\cite{manning1999foundations}
}}
If the populations are identical, we denote distances between $x,y$ as $\theta_P(x,y)$ or $\theta(x,y)$ if the populations are clear from context.
\end{defn}
Importantly, the square-root in the definition arises naturally from the bounds we are able to prove, and is dictated by the form of Pinsker's inequality~\cite{cover}, ensuring that  distances along a sequence of successive opinion vectors sum linearly.
Insofar as the JS divergence is a true distance metric, so is ours, with the exception of the requirement to be 0 if and only if opinion vectors are identical. Thus, our distance is technically a pseudo-metric because distinct opinion vectors can induce the same distributions over each index, and thus evaluate to a zero distance. This is desirable in our case because we do not want our distance to be  sensitive to socially irrelevant changes: Two opinion vectors that do not share all specific opinions, but those in which they differ do not condition difference in still other opinions (e.g., they may be fluidly switched between without consequence for other opinions), will have a distance of $0$.  The intuition is that not all opinion variations are equally important or likely, and our distance is designed to be sensitive to those that matter in that they condition socio-cultural cascades of broad disagreement.

We can  extend our distance definition to characterize difference between an individual and a group (a sub-population), or between two groups, as follows:
\begin{defn}[Metric Between Individuals and Groups, and Two Groups]
Using Hausdorff metric between sets:
\cgather{
\forall x \in P, y \in Q, \left \{ \begin{array}{l} \theta(x,Q) = \min_{y \in Q} \theta(x,y)\\
\theta(P,Q) =  \max \left \{ \max_{x \in P} \theta(x,Q) ,\max_{y \in Q} \theta(y,P) 
\right \} \end{array} \right. }
\end{defn}

\subsection*{Estimating Goodness of Fit}
For our modeling to be reliable, we need a quantitative test of how well our model represents the survey data. Here, we formulate an explicit model membership test to address this.
\begin{defn}[Membership Probability of an opinion vector]\label{defmem}
Given a population $P$ inducing $\Phi^P$ and an opinion vector $x$, we can compute the membership probability of $x$ in the set of samples modeled well by our model:
\cgather{
\mem{x}^P \triangleq Pr(x \in P) = \prod_{j=1}^N \left ( \Phi^P_j(x_{-j}) \vert_{x_j} \right )
}
which represents the probability that the model generates the sample $x$.
\end{defn}
Note that $x_j$ is the $j^{th}$ entry in $x$, and is thus an element in the set $\Sigma_j$. Because we are predominantly concerned with the case where $\Sigma_j$ is a finite set, $\Phi^P_j(x_{-j}) \vert_{x_j}$ is the entry in the probability mass function corresponding to the element of $\Sigma_j$ which appears at the  $j^{th}$ index in sequence $x$.  
We can assess the goodness of fit of an inferred model by testing if the null hypothesis $H_0$: ``samples have a higher probability of being generated by randomly selecting responses, compared to being generated by the inferred model'' is rejected. We find that for all years $H_0$ is rejected at $>99.99\%$ significance level (\EXTENDED Fig.~\ref{figpval}).

\subsection*{Theoretical Probability Bounds}\label{sec:appendix1}
Our framework allows us to rigorously compute bounds on the log-likelihood of a ``spontaneous'' transition from one opinion vector to another without any change in opinion inputs, events, or background. According to our metric, highly similar opinion vectors may differ only in the intensity of a single attitude, which itself may be variable among others who share all remaining attitudes. By contrast, distant opinion vectors comprise many attitude differences that have rarely, if ever, been held by the same person, such that shifting from one attitude to another would be improbable within the contemporary distribution of opinions. In other words, not all perturbations of an opinion vector are equally likely or equally influential regarding the probability of still other opinions. With the exponentially explosive number of possibilities an opinion vector can vary over a large set of query items, it is computationally intractable to exhaustively model this dynamic. Nevertheless, we constrain the possibilities using patterns distilled with our construction. We show in Theorem~\ref{thmbnd} that at a significance level $\alpha$, with the number of query items $N$, the probability of a spontaneous jump of opinion vector $x$ from population $P$ to an opinion vector $y$ in population $Q$, $Pr(x \rightarrow y)$ is bounded:
\cgather{\label{fundeq}
\mem{y}^Q e^{ \frac{\sqrt{8}N^2}{1-\alpha}\theta(x,y)} \geqq Pr(x \rightarrow y) \geqq \mem{y}^Q e^{-\frac{\sqrt{8}N^2}{1-\alpha}\theta(x,y)}
  }%
  where $\mem{y}^Q$ is the membership probability of opinion vector $y$ in $Q$.

\subsection*{Handling Missing Data \& Constructing Random Poles}
The model naturally handles missing entries during the construction of component decision trees. Additionally, we can compute the distance between partially complete opinion vectors without any additional modification. This follows from the fact that if all responses  $ x_{-i}= \{ x_1, \cdots, x_{i-1},x_{i+1},\cdots, x_{n-1},x_n \}$ other than that at the index $i$ is available, $\Phi_i$ is conditioned on $x_{-i}$, whereas if any other responses are missing, the distribution  $\Phi_i$ is simply conditioned on a smaller set. This allows us to choose a smaller set of GSS or Eurobarometer variables and enumerate responses that reflect the distance between average ideological leanings. We refer to these as ``polar vectors''. The random poles used in this study to calculate average distance were constructed by drawing a random sample of 50 questionnaire items, then populating two random ``poles'' by selecting the two most common (or modal) responses to each item and randomly assigning them to the two poles. The resulting polar vectors trace the average distance between opinion vectors within the empirical range of survey responses. We recomputed this measure 1000 times to demonstrate the consistency of our results. 

In order to illustrate the relationship between random poles that stably trace the average distance between opinion vectors with more extreme positions, we hand-selected ultra-liberal and ultra-conservative poles ($\wp_\star, \wp^\star$ respectively), enumerated in Table~\ref{tabpolarvec}. In our later exploration of opinions most predictive of presidential voting in the 2016 election, we iteratively discovered maximum discrimination on opinions regarding race-related items ($\nu^\star,\nu_\star$ respectively) and gender-related items ($\mu^\star,\mu_\star$ respectively) as shown in \EXTENDED Table~\ref{tabpres16}.

The polar separation over time matches up closely irrespective of whether we use the left-right poles or the random poles, with a correlation of 0.84 (See Fig.~\ref{figpolplot}a).

\subsection*{Ideological Polarization Measures}

\begin{defn}[Average Separation]\label{defpolsep}
As a function of the inferred model $\Phi^P$ for population $P$, and given random poles $\wp_\star, \wp^\star$, average polar separation is defined as:
  \cgather{
d^\star \triangleq \theta_{\Phi^P}(\wp_\star,\wp^\star)
    }
\end{defn}

\begin{defn}[Ideology index]\label{defido}
  For a bipolar society, the ideology index of an opinion vector $s$ for population $P$ with an inferred model is defined as:
  \cgather{
\eta^P(s) = \frac{\theta_{\Phi^P}(s,\wp_\star)-\theta_{\Phi^P}(s,\wp^\star)}{\theta(\wp_\star,\wp^\star)}
}
where $\wp^\star, \wp_\star$ are the two polar vectors. In general, for a multi-pole society the ideology index measures closeness to one of the randomly selected poles. Thus, in general, the ideology index is a real-valued vector, where the $i^{th}$ component is given by:
\cgather{
\eta^P(s)_i = \frac{\theta_{\Phi^P}(s,\wp_i)- \max_{j \neq i} \theta_{\Phi^P}(s,\wp_j)}{\max_{j\neq i}\theta_{\Phi^P}(\wp_i,\wp_j)}
}
\end{defn}

\paragraph*{Pole-distance features}
Given curated left- and right-leaning pole vectors $v_{\text{left}}$ and $v_{\text{right}}$ constructed from a fixed subset of questionnaire items (Table~\ref{tabpolarvec}), we define respondent-level pole distances as
\[
\theta_{\text{left}}(x) \equiv \theta_P(x,v_{\text{left}}),\qquad
\theta_{\text{right}}(x) \equiv \theta_P(x,v_{\text{right}}),
\]
where $x$ is a (possibly partially observed) response vector and $\theta_P$ denotes the metric induced by the contemporaneous model. These quantities measure proximity, under the learned dependency structure, to fixed ideological reference points and are used as interpretable scalar predictors in downstream analyses.

\paragraph*{Model-derived opinion predictor}
For a target individual $i$ and questionnaire item $j$, we define a scalar opinion predictor as
\[
\text{opinion}_{ij}\;\equiv\;\max_r\,P_{\mathrm{model}}\!\left(X_{ij}=r\mid X_{i,\setminus j}\right),
\]
i.e., the model-implied probability of the most likely response to item $j$, conditional on the individual's observed responses to all other items. This quantity summarizes high-dimensional opinion dependencies learned by the model as a single interpretable feature and does not depend on any low-dimensional embedding.

\begin{defn}[\EMB]\label{defdiameter}
  The \EMB{} of a population $P$ with an inferred distance is defined as:
  \cgather{
  d^P \triangleq \mathbf{E}_{P'\sim P}\max_{x\in P', y\in P'} \theta_{\Phi^P}(x,y) 
}
where $P'$ is a sufficiently large sample from the population $P$.
\end{defn}

\subsection*{Opinion Fragmentation Measures}
We formalize two measures of opinion fragmentation, 1) optimal number of clusters ($\mathcal{C}$) in a wave-specific (and hence year-specific) model, where we optimize the number of clusters using the Bayesian Information Criterion (BIC)~\cite{neath2012bayesian}, and 2) cluster separation ($d_\mathcal{C}$) or opinion dissociation, which is the average distance when we use the BIC-optimal number of clusters. We note that this structure of opinions does not necessarily relate to individuals' affect regarding those from other opinion clusters; empirically, nonfragmented separation has been historically associated with negatively valenced affective views and behaviors with respect to the out-group, and as such, has typically been conceived and measured in similar ways~\cite{iyengar2012affect}.

\subsection*{Race and Gender-Related Indices}
In identifying the item sets that maximize classification accuracy of whether a respondent would vote for Hillary Clinton or Donald Trump in the 2016 US Presidential election, we discovered that race and gender opinions were the most discriminative. We constructed race and gender indices, as well as the full range of others we explored in the following way:

\begin{defn}[Race-related Index]
We define the race-related index for an opinion vector $s$ from a population $P$ as:
   \cgather{
R^P(s) = \frac{\theta_{\Phi^P}(\mu^\star,s) - \theta_{\Phi^P}(\mu_\star,s)}{\theta_{\Phi^P}(\mu_\star,\mu^\star)}
}
\end{defn}

\begin{defn}[Gender-related Index]
We define the gender-related index for an opinion vector $s$ from a population $P$ as:
   \cgather{
S^P(s) = \frac{\theta_{\Phi^P}(\nu^\star,s) - \theta_{\Phi^P}(\nu_\star,s)}{\theta_{\Phi^P}(\nu^\star,\nu_\star)}
}
\end{defn}
If the population is fixed, $e.g.$ if we are considering a single year with its corresponding distances, the denominators can be ignored in the definition of race and gender indices, as we do in our second validation exercise (prediction of the 2016 US Presidential election outcome).

\subsection*{Reconstruction Approach through Sampling}
The inferred model can be used to optimally impute missing entries in an opinion vector, factoring in the constraints that the remaining known responses to the rest of the opinion vector confers.
Given a population $P$ inducing a model $\Phi^P$, we can sample the neighborhood of an opinion vector $x$, factoring in the inferred dependencies captured by $\Phi^p$. This induces a random field $\mathcal{N}(x,\Phi^P,\mu)$ taking values in $\prod_{i=1}^N \Sigma_i$. A specific realization for $\mathcal{N}(x,\Phi^P,\mu) = \zeta(x,\Phi^P,\mu)$ is computed as shown in Algo.~\ref{alg:Qsampling}. Note that $\zeta(x,\Phi^P,\mu)$ is a random function of its inputs, and can potentially change each time it is evaluated, and as described above, outputs a realization of the random field $\mathcal{N}(x,\Phi^P,\mu)$. We call $\zeta$ our \emph{sampler}.

\begin{defn}[Sampling]
Given a population $P$ inducing a model $\Phi^P$, we can sample the neighborhood of an opinion vector $x$ via our sampling algorithm, denoted by $\zeta(x,\Phi^P,\mu)$ (See Algo.~\ref{alg:Qsampling}). Here $\mu$ denotes a baseline or average probability of the $i^{th}$ item getting perturbed by random chance, which is estimated as scaling with the variance of responses observed for that item in the overall population.
\end{defn}

Thus, the reconstruction approach used in this study may be described as follows: Let $x$ be a partial opinion vector, with a missing response at index $i^\star \in \I$. We carry out opinion sampling as follows:
\cgather{
x \leftarrow \zeta(x,\Phi^P,\mu)
}%
stopping when $i^\star$ has been populated. This sampling algorithm realizes a probabilistic dynamical system:
\cgather{
x \rightarrow \zeta(x,\Phi^P,\mu) \rightarrow \zeta(\zeta(x,\Phi^P,\mu),\Phi^P,\mu) \rightarrow \cdots
}%
which also induces a (deterministic) dynamical system if we opt for a maximum likelihood choice for the perturbations, $i.e.$, if
\cgather{
\zeta(x,\Phi^P,\mu) \triangleq \argmax_{\sigma \in \Sigma_i} \Phi^P(x_{-i})\vert_\sigma
}%
Note, that such a dynamical system has fixed points $x^\star$ defined by:
\cgather{
x^\star \vert_i = \argmax_{\sigma \in \Sigma_i} \Phi^P(x_{-i})\vert_\sigma
}%
which can be interpreted as the stable thought centers in society.

In general, we sample the joint distribution of responses to the set of query items in the survey. Note that our model is a means of estimating conditional distributions, and a direct sampling of the ultra high-dimensional joint distribution is intractable both computationally, and due to the impractical sample complexity required for such an approach. Nevertheless, we can easily show that our sampling approach samples from this joint distribution asymptotically.

\begin{thm}[Convergence of sampling]
The sampling algorithm described in Algo.~\ref{alg:Qsampling} samples the joint distribution of the survey items.
\end{thm}
\begin{proof}
The sampling algorithm is identical to Gibb's sampling~\cite{casella1992explaining}, which has the required property.
\end{proof}

\subsection*{Analysis of Causal Drivers underlying Societal Polarization}
We consider GDP ($g_D$), GNP ($g_N$) , GNI (($g_I$), trade balance ($g_T$), poverty index ($g_P$), US population, S\&P 500 yearly close prices ($g_M$) and political representation in the US Congress ($g_C$) and the Senate ($g_S$) as putative factors driving societal polarization (See Fig.~\ref{figpolplot}f). We fit multi-variable regression models to the polarization measures estimated over time choosing the regression equations via minimizing AIC over a large set of randomly generated equations, which led to the optimal regression equations:
\cgather{
\mathcal{C} = g_D + g_P + g_T + g_N + g_M + g_S g_C}
\cgather{
d_\mathcal{C} = g_D + g_P + g_T + g_N + g_M + g_S g_C}
\cgather{
d^P = g_D + g_P + g_T + g_N + g_M + g_S g_C  + d_\mathcal{C}}
\cgather{
d^\star = g_D + g_P + g_T + g_N + g_M + g_S g_C + d_\mathcal{C}}%
Importantly, not all putative factors show up in the optimized equations, and not all factors included emerge as significant (See Fig.~\ref{figpolplot}d).

We also carried out pairwise Granger tests on all combinations of economic/political (9) and polarization variables (4), $i.e.$ in total $4 \times 9 \times 2 = 72$ such possible relations were tested, out of which seven directed links turn out to be statistically significant (Fig.~\ref{figpolplot}e). We allowed for a range of time delays or lags in the Granger tests to ascertain if the relationships turn out to be significant with some time lag measured in the unit of years. Two out of the four significant relationships from ideological fragmentation to polarization showed up with a lag of three years.

While correlation is not a measure of statistical causality, computing the Pearson's correlation matrix (Fig.~\ref{figpolplot}f) reveals a strong association between putative economic and political drivers and our measures of polarization, as defined in this study.

\subsection*{Proof of Probability Bounds}\label{sec:appendix2}

\begin{thm}[Probability Bound]\label{thmbnd}
Given an opinion vector $x$ of length $N$ that transitions to $y\in Q$, we have the following bounds at significance level $\alpha$.
\cgather{
\mem{y}^Q e^{ \frac{\sqrt{8}N^2}{1-\alpha}\theta(x,y)} \geqq Pr(x \rightarrow y) \geqq \mem{y}^Q e^{-\frac{\sqrt{8}N^2}{1-\alpha}\theta(x,y)}
  }%
  where $\mem{y}^Q$ is the membership probability of  $y$ in the  population $Q$ (See Def.~\ref{defmem}), and $\theta(x,y)$ is the distance between $x,y$ (See Def.~\ref{defqdistance}).
\end{thm}
\begin{proof}
Using Sanov's theorem~\cite{cover} on large deviations, we conclude that the probability of a spontaneous jump from  $x\in P$ to  $y\in Q$, with the possibility $P \neq Q$, is given by:
\cgather{\label{eq29}
  Pr(x\rightarrow y) =\prod_{i=1}^N \left ( \Phi^P_i(x_{-i}) \vert_{y_i} \right )
}
Writing the factors on the right hand side as:
\cgather{
 \Phi^P_i(x_{-i}) \vert_{y_i} =  \Phi^Q_i(y_{-i}) \vert_{y_i} \left (  \frac{\Phi^P_i(x_{-i}) \vert_{y_i}}{\Phi^Q_i(y_{-i}) \vert_{y_i}}  \right )
}%
we note that $\Phi^P_i(x_{-i})$, $\Phi^Q_i(y_{-i})$ are distributions on the same index $i$, and hence:
  \cgather{
\vert  \Phi^P_i(x_{-i})_{y_i} - \Phi^Q_i(y_{-i})_{y_i}\vert \leqq \sum_{y_i \in \Sigma_i} \vert  \Phi^P_i(x_{-i})_{y_i} - \Phi^Q_i(y_{-i})_{y_i}\vert 
}%
Using a standard refinement of Pinsker's inequality~\cite{fedotov2003refinements}, and the relationship of Jensen-Shannon divergence with  total variation, we get:
\cgather{
  \theta_i \geqq \frac{1}{8} \vert  \Phi^P_i(x_{-i})_{y_i} - \Phi^Q_i(y_{-i})_{y_i}\vert^2
\Rightarrow \left   \lvert  1  - \frac{\Phi^Q_i(y_{-i})_{y_i}}{\Phi^P_i(x_{-i})_{y_i}} \right \rvert \leqq \frac{1}{a_0}\sqrt{8 \theta_i}
}%
where $a_0$ is the smallest non-zero probability value of generating the entry at any index. We will see that this parameter is related to the statistical significance of our bounds. First, we can formulate a lower bound as follows:
\cgather{\label{eqLB}
 \log \left  ( \prod_{i=1}^N   \frac{\Phi^P_i(x_{-i}) \vert_{y_i}}{\Phi^Q_i(y_{-i}) \vert_{y_i}}  \right )
  = \sum_i \log  \left  (  \frac{\Phi^P_i(x_{-i}) \vert_{y_i}}{\Phi^Q_i(y_{-i}) \vert_{y_i}}  \right )
\geqq \sum_i \left  ( 1- \frac{\Phi^Q_i(y_{-i})_{y_i}}{\Phi^P_i(x_{-i})_{y_i}} \right ) \geqq  \frac{\sqrt{8}}{a_0}\sum_i\theta_i^{1/2} = -\frac{\sqrt{8}N}{a_0}\theta
}%
Similarly,  the upper bound may be derived as:
\cgather{\label{eqUB}
\log \left  ( \prod_{i=1}^N   \frac{\Phi^P_i(x_{-i}) \vert_{y_i}}{\Phi^Q_i(y_{-i}) \vert_{y_i}}  \right )
  = \sum_i \log  \left  (  \frac{\Phi^P_i(x_{-i}) \vert_{y_i}}{\Phi^Q_i(y_{-i}) \vert_{y_i}}  \right ) \leqq \sum_i \left  ( \frac{\Phi^Q_i(y_{-i})_{y_i}}{\Phi^P_i(x_{-i})_{y_i}} - 1 \right ) \leqq \frac{\sqrt{8}N}{a_0}\theta
}%
Combining Eqs.~\ref{eqLB} and \ref{eqUB}, we conclude:
\cgather{
\mem{y}^Q e^{ \frac{\sqrt{8}N}{a_0}\theta} \geqq Pr(x \rightarrow y) \geqq \mem{y}^Q e^{-\frac{\sqrt{8}N}{a_0}}
}%
Now, interpreting $a_0$ as the probability of generating an unlikely event below our desired threshold ($i.e.$ a ``failure''), we note that the probability of generating at least one such event is given by $1-(1-a_0)^N$. Hence if $\alpha$ is the pre-specified significance level, we have for $N >> 1 $:
\cgather{
 a_0 \approx (1 -\alpha)/N
}%
Hence, we conclude, that at significance level $\geqq \alpha$, we have bounds:
\cgather{
\mem{y}^Q e^{ \frac{\sqrt{8}N^2}{1-\alpha}\theta} \geqq Pr(x \rightarrow y) \geqq \mem{y}^Q e^{-\frac{\sqrt{8}N^2}{1-\alpha}\theta}
  }%
\end{proof}
\begin{rem}
This bound can be rewritten in terms of the log-likelihood of a spontaneous jump with constants independent of the initial sequence $x$ as:
\cgather{
\left \lvert \log Pr(x \rightarrow y) -C_0 \right \vert \leqq C_1 \theta
}%
where the constants are given by:
\calign{
C_0 &= \log \mem{y}^Q \\
C_1 &= \frac{\sqrt{8} N^2}{1-\alpha}
}%
\end{rem}
}

 \setcounter{figure}{0}
 \renewcommand{\figurename}{Supplementary Fig.}
 \setcounter{table}{0}
 \renewcommand{\tablename}{Supplementary Table}
\renewcommand{\thefigure}{S\arabic{figure}}
\renewcommand{\thetable}{S\arabic{table}}

\input{Figures/algo}
\input{extfiguresandtables}

\end{document}

%% file: Figures/scheme.tex
 \begin{tikzpicture}
    \node (A) at (0,0.0) {
      \includegraphics[width=.99\textwidth]{Figures/scheme1}};
    \node[anchor=north west] (B) at ([yshift=-.35in]A.south west) {
      \includegraphics[width=.5\textwidth]{Figures/scheme2}};
    \node[anchor=south west] (C) at ([yshift=0in]B.south east) {
      \includegraphics[width=.4\textwidth]{Figures/scheme3}};

    \node[anchor=north west] (D) at ([yshift=-0.3in]B.south west) {
      \includegraphics[width=\textwidth]{Figures/polscheme}};

    \node[anchor=north,text=CadetBlue4,font=\bf\sffamily] (T1) at ([yshift=.3in,xshift=-.55in]C.south) {learned model};
    \node[inner sep=1pt,anchor=north,text=gray,fill=white,align=center,font=\bf\sffamily\fontsize{7}{7}\selectfont] (T1) at ([yshift=1.75in,xshift=-.65in]C.south) {missing\\responses};

    \node[anchor=south west] (L1) at (A.north west) {{\Large a.} Conceptual framework};
    \node[anchor=south west] (L2) at (B.north west) {{\Large b.} Measuring distance between  worldviews};
    \node[anchor=south west] (L4) at ($(L1.north west)!(D.north west)!(L1.south west)$) {{\Large d.} Generalizable polarization metrics induced by the cognet framework};
    \node[anchor=south west] (L3) at ($(L2.south west)!(C.west)!(L2.south east)$) {{\Large c.} Worldview reconstruction};
  \end{tikzpicture}

%% file: figuresandtables.tex
\ifFIGS
\begin{figure*}[!ht]
\centering

  \tikzexternalenable
  \tikzsetnextfilename{qdep}

  \centering 
   \iftikzX
   \input{Figures/qdep1.tex}
    \else \includegraphics[width=0.99\textwidth]{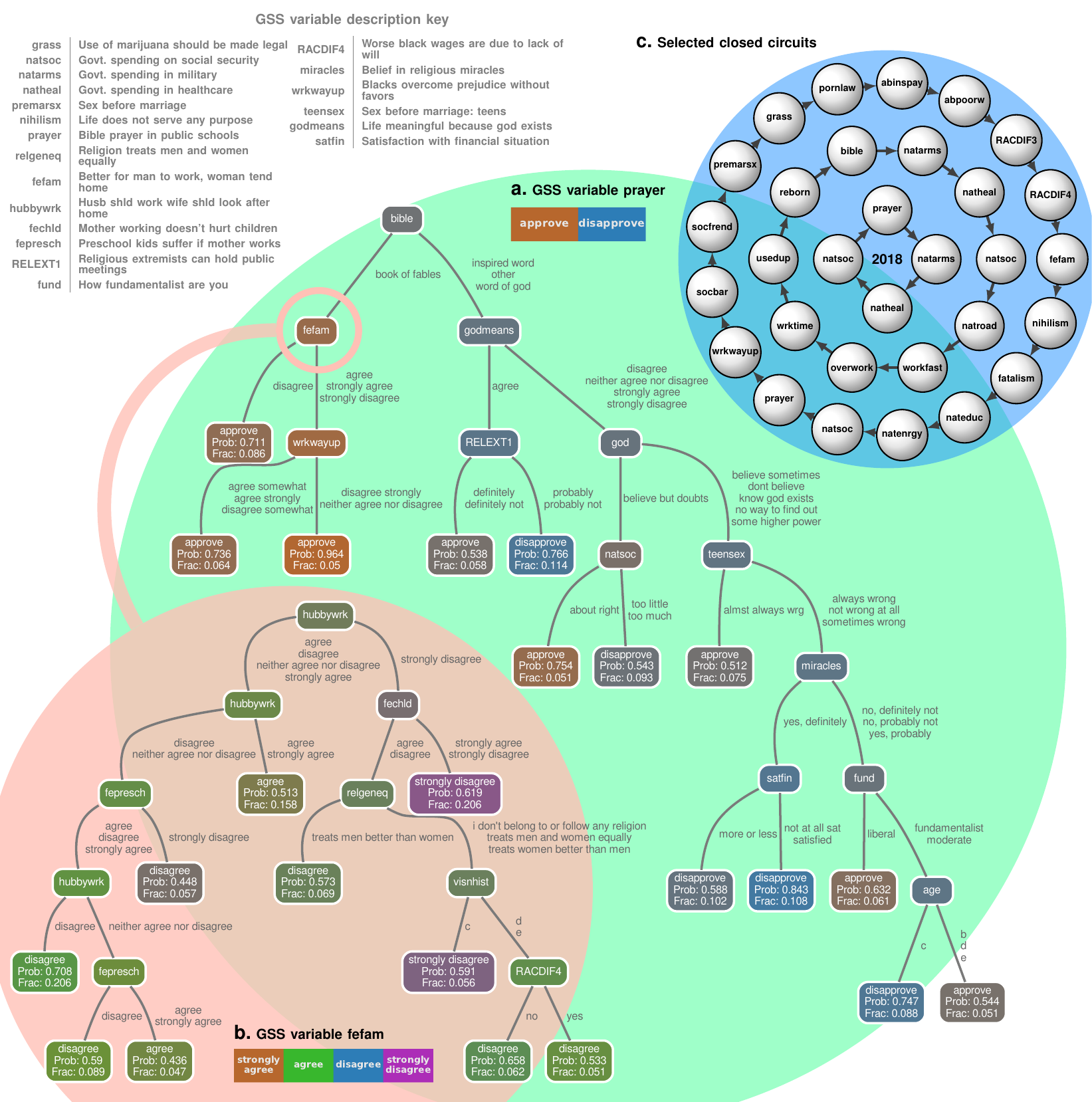}
    \fi

    \captionN{\textbf{Opinion dependency framework.} Panel \textbf{a} illustrates some inferred dependencies in the \LSM inferred for the 2018 GSS survey. More specifically, we illustrate a selected set of closed shortest-path circuits among GSS variables, showing the interplay of social, political, demographic, and educational backgrounds. Panel b and c illustrate two specific conditional inference trees inferred for the GSS variable \textbf{prayer} (support of bible prayer in public schools)  and \textbf{fefam} (It is better for men to work and women tend home) respectively. Note that that these variables  may be predicted using these trees using responses to other GSS variables as features, and the variables that act as features in these trees, are predicted by their own inference trees. For example, the \textbf{prayer} tree (panel \textbf{b}) uses \textbf{fefam} (panel \textbf{c}) as a feature. Descriptions of the GSS variables used in these two trees are shown in the top left inset. Node colors correspond to the response distribution characterized by that node: colors of the ``pure'' responses ($e.g.,$ purely ``approve'' or purely ``disapprove'' in panel \textbf{b}) are shown under the panel titles. Because the nodes have a non-degenerate distribution over possible responses, the actual node color is a mixture of the colors of the pure responses. In the terminal nodes, ``Prob.'' refers to the probability of the chosen decision, and ``Frac.'' denotes the probability of ending up in that leaf.}\label{figqnet0}

\end{figure*}
\else
\refstepcounter{figure}\label{figqnet0}
\fi


\ifFIGS
\begin{table*}[!ht]
  \captionN{Polar response vectors on a fixed set of socially contentious topics$^\star$}\label{tabpolarvec}
  \fontsize{8}{8}\selectfont
\input{Figures/polar.tex}

\flushleft
$^\star$ No actual respondent is expected to align perfectly with these poles. However, a conservative is expected to lean towards the conservative pole and vice versa, $i.e$, the ideology index (Def.~\ref{defido}) for a conservative is expected to be negative.
\end{table*}
\else
\refstepcounter{figure}\label{tabpolarvec}
\fi
\ifFIGS
\begin{figure*}[!ht]
   \def\FIGNAME{reconst}
  \tikzexternalenable
  \tikzsetnextfilename{\FIGNAME}
  \centering

  \iftikzX
\input{Figures/recon}
  \else \includegraphics[width=0.9\textwidth]{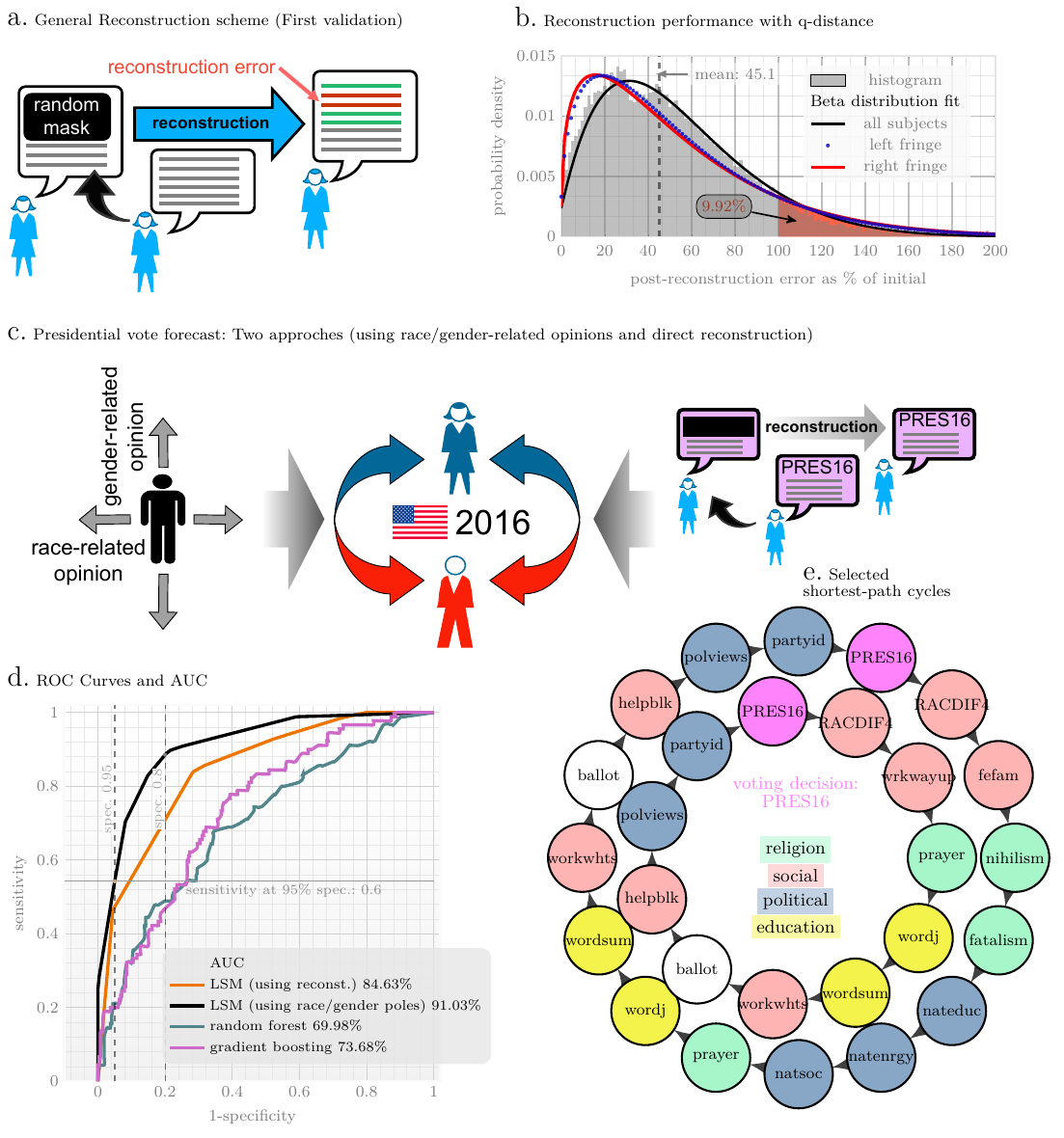}
  \fi


    
  
  
  \vspace{-10pt}
  
  \captionN{\textbf{Missing opinion reconstruction.} We mask opinions for a randomly chosen 80\% of the available responses in the out-of-sample participants within the polar items shown in Table~\ref{tabpolarvec} (panel \textbf{a}), and reconstruct them using opinion-vector sampling as described in \EXTENDED methods. Panel \textbf{b} shows the distribution of the post-reconstruction  error (measured by the inferred difference between estimated opinion and ground-truth vectors), as a fraction of the pre-reconstruction error. Any result less than 100\% is an improvement, with error $> 100\%$ indicates that our reconstruction did not successfully improve the assessment of the masked opinions. We note that we can reduce the error in $>90\%$ of the participants. \EXTENDED Tables~\ref{tabrecon20180}, \ref{tabrecon20181}, \ref{tabrecon20182}, \ref{tabrecon20160}, \ref{tabrecon20080} and \ref{tabreconbad2008B2} show examples of actual reconstruction, comparing ground-truth responses with estimated ones in randomly chosen participants, with Table~\ref{tabreconbad2008B2} showing an example where the reconstruction was not very successful. The probability of such poor reconstruction is small, as shown in panel b. We test if we can forecast individual voting in the 2016 presidential election (GSS variable PRES16), using either reconstruction of the masked response or a selected set of variables to localize subjects in a race/gender-related opinion plane (See \EXTENDED Table~\ref{tabpres16} and panel \textbf{c}). Panel \textbf{d} shows the ROC curves, demonstrating that we achieve out-of-sample AUC$>90\%$, beating out standard ML models using responses as features. Panel \textbf{e} illustrates two shortest path cycles involving the target GSS variable PRES16, showing  dependencies across social, political, educational and religious beliefs. }\label{figrecon}
\end{figure*}
\else
\refstepcounter{figure}\label{figrecon}
\fi


\ifFIGS
\begin{figure*}[!ht]
  \def\FIGNAME{polplot}
  \tikzexternalenable
  \tikzsetnextfilename{\FIGNAME}
  \centering
   \iftikzX
   \input{Figures/polplot}
    \else \includegraphics[width=0.8\textwidth]{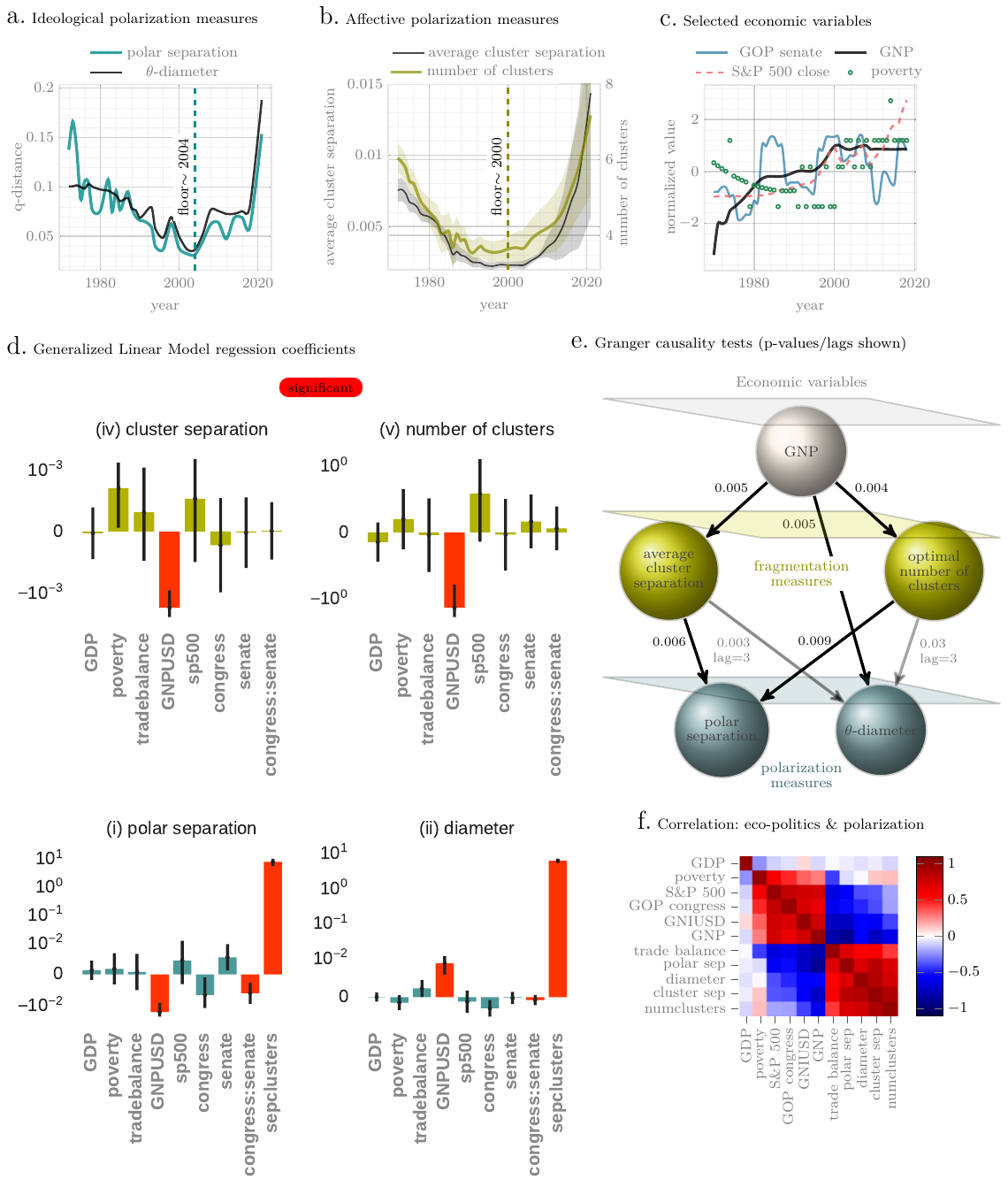}
    \fi
    \vspace{-10pt}
    

\captionN{\textbf{Polarization and economic covariates.} Panel \textbf{a} shows the temporal variation of separation-oriented measures of ideological polarization, which attain a minimum around 2004. Panel \textbf{b} shows the corresponding variation in opinion fragmentation measures, which attain a minimum between approximately 1996--2000. Panel \textbf{c} plots a subset of macroeconomic and political covariates considered in this study, including Gross National Product (GNP), fraction of GOP Senate representation, end-of-year S\&P~500 closing prices, and the U.S.~Census Bureau standard index of national poverty. Panel \textbf{d} summarizes generalized linear models with polarization-related measures as response variables (subpanels i--iv): GNP is the only significant covariate for fragmentation measures, while separation-oriented measures are associated with GNP as well as contemporaneous fragmentation and GOP Senate representation. Panel \textbf{e} presents statistically significant results from Granger-causal predictive temporal precedence analyses, consistent with a predictive ordering in which variation in GNP precedes changes in fragmentation measures, which in turn precede changes in separation-oriented polarization measures. Panel \textbf{f} shows Pearson correlations among the same variables, placing economic covariates as a bridge between clusters of deformation summaries and corroborating the observed temporal associations.}
\label{figpolplot}

\end{figure*}
\else 
\refstepcounter{figure}\label{figpolplot}
\fi
\ifFIGS
\begin{figure*}
 \def\FIGNAME{europol}
  \tikzexternalenable
  \tikzsetnextfilename{\FIGNAME}
  \centering
   \iftikzX
   \input{Figures/europol}
    \else \includegraphics[width=\textwidth]{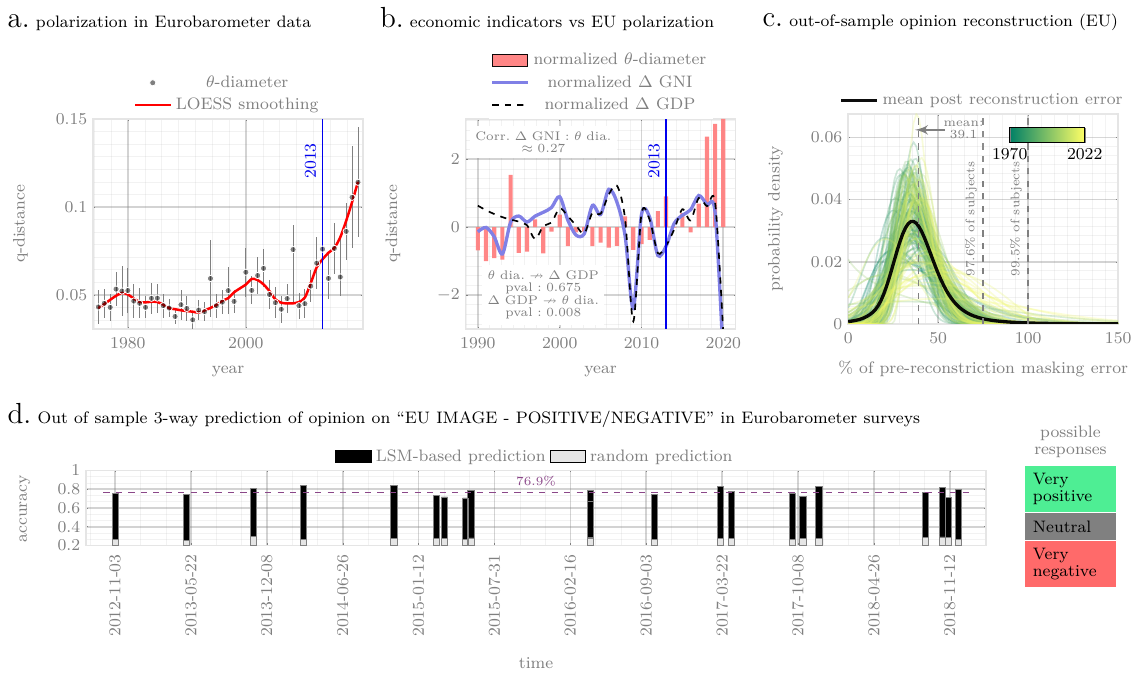}
    \fi
    \vspace{-10pt}
    
    \captionN{Panel \textbf{a}, Polarization in the EU estimated via the \EMB (maximum 
$\theta$-separation) of survey data, showing runaway polarization in the post-2010 period, with significant worsening after 2013. Panel \textbf{b}, GDP and GNI are computed to have a causla influence with the p-value for the hypothesis that  changes in GDP does not  Granger-cause the observed polarization being 0.008. Panel \textbf{c}, out-of-sample opinion reconstruction reduces error in greater than 99.5\% of the participants. Panel \textbf{d}, Three-way accuracy for estimating the opinion of out-of-sample participants on EU IMAGE, achieving an  average of 76.9\% compared to the $\approx 30\%$ for the random predictor.  }\label{figeuropol}
\end{figure*}
\else
\refstepcounter{figure}\label{figeuropol}
\fi

\ifFIGS
\begin{figure*}
 \def\FIGNAME{demog}
  \tikzexternalenable
  \tikzsetnextfilename{\FIGNAME}
  \centering
   \iftikzX
   \input{Figures/demog}
    \else \includegraphics[width=.90\textwidth]{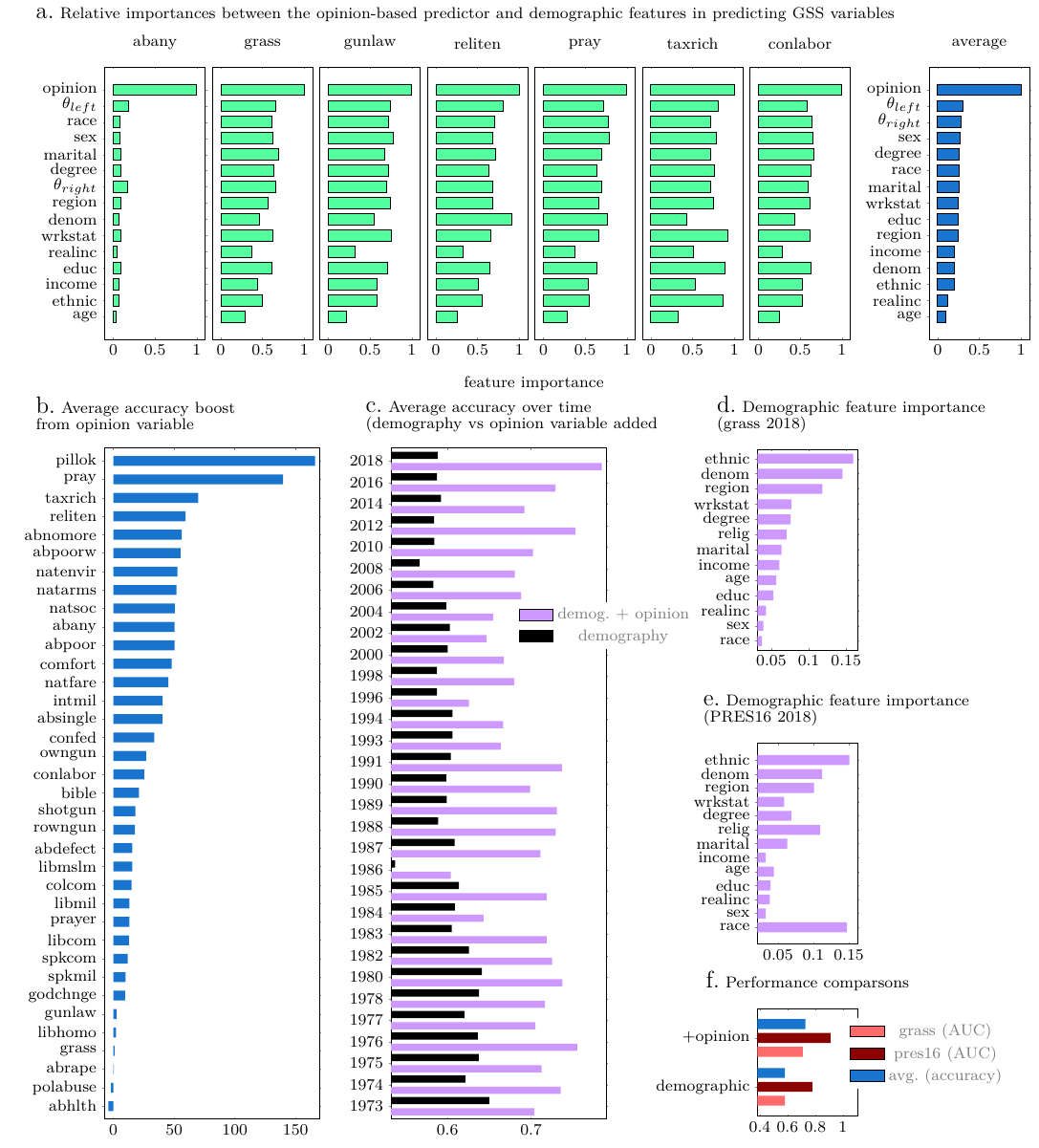}
    \fi
    \vspace{-1pt}

\captionN{
\textbf{\LSM-derived predictors improve out-of-sample prediction beyond demographics.}
Panel \textbf{a} compares normalized feature importances in random-forest models that predict GSS outcomes using standard demographic covariates together with \LSM-derived scalar predictors. For readability, panel \textbf{a} displays seven representative targets (\texttt{abany, grass, gunlaw, reliten, pray, taxrich, conlabor}); however, quantities labeled ``average'' are aggregated over the full set of predictable GSS variables and survey years. The primary \LSM-derived feature is a topic-specific \texttt{opinion} predictor, defined for respondent $i$ and target item $j$ as the \LSM-implied probability of the most common response for item $j$ conditional on the individual’s remaining observed responses (see \METHODS). Two additional \LSM-derived features, $\theta_{\text{left}}$ and $\theta_{\text{right}}$, are pole-distance measures defined as $\theta_P(x,v_{\text{left}})$ and $\theta_P(x,v_{\text{right}})$, i.e., \LSM metric distances from respondent vector $x$ to fixed left- and right-leaning reference pole vectors constructed from Table~\ref{tabpolarvec} (see \METHODS, Pole-distance features).
Panel \textbf{b} shows accuracy boosts for the highest-performing targets, with gains averaged over survey years, when augmenting demographics with the \LSM-derived predictors.
Panel \textbf{c} shows year-by-year average out-of-sample accuracy aggregated over the full set of predictable GSS variables from 1973--2018, comparing demographics-only models to models augmented with the \LSM-derived predictors.
Panels \textbf{d} and \textbf{e} show demographic-only feature importances for \texttt{grass} (2018) and \texttt{pres16} (2018), illustrating the demographic baseline.
Panel \textbf{f} summarizes the aggregate performance change when including the \texttt{opinion} feature, showing the average improvement in prediction beyond demographics.
}\label{figdemographic}

\end{figure*}
\else
\refstepcounter{figure}\label{figdemographic}
\fi

%% file: Figures/polar.tex
\begin{tabular}{R{.5in}L{3in}R{1.2in}L{1.2in}}\hline
 index & description & conservative pole ($\wp_\star$) & liberal pole ($\wp^\star$)\\\hline
 \cellcolor{gray!50}abany & abortion  should  be  legal  if  mother  wants  it  for  any  reason & \cellcolor{IndianRed1!50}no & \cellcolor{Blue1!30}yes \\\hline
 \cellcolor{gray!50}abdefctw & abortion  is  wrong  if  there  is  a  strong  chance  of  serious  defect  in  the  baby & \cellcolor{IndianRed1!50}always  wrong & \cellcolor{Blue1!30}not  wrong  at  all \\\hline
 \cellcolor{gray!50}abdefect & abortion  should  be  legal  if  there  is  a  strong  chance  of  serious  defect  in  baby & \cellcolor{IndianRed1!50}no & \cellcolor{Blue1!30}yes \\\hline
 \cellcolor{gray!50}abhlth & abortion  should  be  legal  if  mother's  own  health  is  seriously  endangered  by  the  pregnancy & \cellcolor{IndianRed1!50}no & \cellcolor{Blue1!30}yes \\\hline
 \cellcolor{gray!50}abnomore & abortion  legal  if  mother  does  not  want  any  more  children & \cellcolor{IndianRed1!50}no & \cellcolor{Blue1!30}yes \\\hline
 \cellcolor{gray!50}abpoor & abortion  should  be  legal  if    family  has  a  very  low  income  and  cannot  afford  any  more  children & \cellcolor{IndianRed1!50}no & \cellcolor{Blue1!30}yes \\\hline
 \cellcolor{gray!50}abpoorw & wrong  for  woman  to  get  abortion  if  low  income & \cellcolor{IndianRed1!50}always  wrong & \cellcolor{Blue1!30}not  wrong  at  all \\\hline
 \cellcolor{gray!50}abrape & abortion  should  be  legal  if  mother  pregnant  by  rape & \cellcolor{IndianRed1!50}no & \cellcolor{Blue1!30}yes \\\hline
 \cellcolor{gray!50}absingle & abortion  should  be  legal  if  mother  is  not  married  and  does  not  want  to  marry  the  man & \cellcolor{IndianRed1!50}no & \cellcolor{Blue1!30}yes \\\hline
 \cellcolor{gray!50}bible & the  bible  is  the  actual  word  of  god  and  is  to  be  taken  literally  or  is  a  book  of  fables & \cellcolor{IndianRed1!50}inspired  word & \cellcolor{Blue1!30}book  of  fables \\\hline
 \cellcolor{gray!50}colcom & communist  allowed  to  teach  in  a  college & \cellcolor{IndianRed1!50}fired & \cellcolor{Blue1!30}not  fired \\\hline
 \cellcolor{gray!50}colmil & militarists  be  allowed  to  teach  in  a  college  or  university & \cellcolor{IndianRed1!50}not  fired & \cellcolor{Blue1!30}not  allowed \\\hline
 \cellcolor{gray!50}comfort & practicing  a  religion  helps  people  to  gain  comfort  in  times  of  trouble  and  sorrow & \cellcolor{IndianRed1!50}strongly  agree & \cellcolor{Blue1!30}strongly  disagree \\\hline
 \cellcolor{gray!50}confed & confidence  in  federal  government & \cellcolor{IndianRed1!50}hardly  any & \cellcolor{Blue1!30}a  great  deal \\\hline
 \cellcolor{gray!50}conlabor & confidence  in  organized  labor & \cellcolor{IndianRed1!50}hardly  any & \cellcolor{Blue1!30}a  great  deal \\\hline
 \cellcolor{gray!50}godchnge & which  best  describes  your  beliefs  about  god & \cellcolor{IndianRed1!50}believe  now,  always  have & \cellcolor{Blue1!30}don't  believe  now,  never  have \\\hline
 \cellcolor{gray!50}grass &   use  of  marijuana  should  be  made  legal & \cellcolor{IndianRed1!50}not  legal & \cellcolor{Blue1!30}legal \\\hline
 \cellcolor{gray!50}gunlaw &   require  a  person  to  obtain  a  police  permit  before  he  or  she  could  buy  a  gun & \cellcolor{IndianRed1!50}oppose & \cellcolor{Blue1!30}favor \\\hline
 \cellcolor{gray!50}intmil & interest  in  issues  about  military  and  defense  policy & \cellcolor{IndianRed1!50}very  interested & \cellcolor{Blue1!30}not  at  all  interested \\\hline
 \cellcolor{gray!50}libcom & communist  books  allowed  in  your  public  library & \cellcolor{IndianRed1!50}remove & \cellcolor{Blue1!30}not  remove \\\hline
 \cellcolor{gray!50}libhomo & book  in  favor  of  homosexuality  allowed  in  public  library & \cellcolor{IndianRed1!50}remove & \cellcolor{Blue1!30}not  remove \\\hline
 \cellcolor{gray!50}libmil & allow  militarists  book  in  library & \cellcolor{IndianRed1!50}not  remove & \cellcolor{Blue1!30}remove \\\hline
 \cellcolor{gray!50}libmslm & allow  anti-american  muslim  clergymen's  books  in  library & \cellcolor{IndianRed1!50}remove & \cellcolor{Blue1!30}not  remove \\\hline
 \cellcolor{gray!50}maboygrl & mother’s  gene  decides  whether  the  baby  is  a  boy  or  a  girl & \cellcolor{IndianRed1!50}true & \cellcolor{Blue1!30}false \\\hline
 \cellcolor{gray!50}natarms & govt  spending  on  military & \cellcolor{IndianRed1!50}about  right & \cellcolor{Blue1!30}too  much \\\hline
 \cellcolor{gray!50}natenvir & govt  spending  on  environment & \cellcolor{IndianRed1!50}too  much & \cellcolor{Blue1!30}too  little \\\hline
 \cellcolor{gray!50}natfare & govt  spending  on  welfare & \cellcolor{IndianRed1!50}too  much & \cellcolor{Blue1!30}too  little \\\hline
 \cellcolor{gray!50}natsoc & govt  spending  on  social  security & \cellcolor{IndianRed1!50}too  much & \cellcolor{Blue1!30}too  little \\\hline
 \cellcolor{gray!50}owngun & have  in  your  home  any  guns  or  revolvers & \cellcolor{IndianRed1!50}yes & \cellcolor{Blue1!30}no \\\hline
 \cellcolor{gray!50}pillok & birth  control  should  be  available  to  teenagers  between  the  agesof  14  and  16  if  their  parents  do  not  approve & \cellcolor{IndianRed1!50}strongly  disagree & \cellcolor{Blue1!30}strongly  agree \\\hline
 \cellcolor{gray!50}pilloky & birth  control  to  teenagers  14-16 & \cellcolor{IndianRed1!50}strongly  disagree & \cellcolor{Blue1!30}strongly  agree \\\hline
 \cellcolor{gray!50}polabuse & policeman  can  strike  a  citizen  who  says  vulgar  and  obscene  things  to  the  policeman & \cellcolor{IndianRed1!50}no & \cellcolor{Blue1!30}yes \\\hline
 \cellcolor{gray!50}pray & about  how  often  do  you  pray & \cellcolor{IndianRed1!50}several  times  a  day & \cellcolor{Blue1!30}never \\\hline
 \cellcolor{gray!50}prayer & Bible  prayer  in  public  schools & \cellcolor{IndianRed1!50}disapprove & \cellcolor{Blue1!30}approve \\\hline
 \cellcolor{gray!50}prayfreq & about  how  often  do  you  pray & \cellcolor{IndianRed1!50}several  times  a  day & \cellcolor{Blue1!30}never \\\hline
 \cellcolor{gray!50}religcon & religions  bring  more  conflict  than  peace & \cellcolor{IndianRed1!50}strongly  disagree & \cellcolor{Blue1!30}strongly  agree \\\hline
 \cellcolor{gray!50}religint & people  with  very  strong  religious  beliefs  are  often  too  intolerant  of  others & \cellcolor{IndianRed1!50}strongly  disagree & \cellcolor{Blue1!30}strongly  agree \\\hline
 \cellcolor{gray!50}reliten & would  you  call  yourself  a  strong  religious  person & \cellcolor{IndianRed1!50}strong & \cellcolor{Blue1!30}no  religion \\\hline
 \cellcolor{gray!50}rowngun & own  a  gun & \cellcolor{IndianRed1!50}yes & \cellcolor{Blue1!30}no \\\hline
 \cellcolor{gray!50}shotgun & own  a  shotgun & \cellcolor{IndianRed1!50}yes & \cellcolor{Blue1!30}no \\\hline
 \cellcolor{gray!50}spkcom & communist  allowed  to  make  a  speech  in  your  community & \cellcolor{IndianRed1!50}not  allowed & \cellcolor{Blue1!30}allowed \\\hline
 \cellcolor{gray!50}spkmil & militarists  allowed  to  make  a  speech  in  your  community & \cellcolor{IndianRed1!50}allowed & \cellcolor{Blue1!30}not  allowed \\\hline
 \cellcolor{gray!50}taxrich & describe  taxes  in  america  today & \cellcolor{IndianRed1!50}about  right & \cellcolor{Blue1!30}much  too  low \\\hline
 \cellcolor{gray!50}viruses & antibiotics  kill  viruses  as  well  as  bacteria & \cellcolor{IndianRed1!50}definitely  true & \cellcolor{Blue1!30}definitely  not  true \\\hline
\hline\end{tabular}

%% file: Figures/polplot.tex
\newcommand{\drawcb}[2]{\addplot [forget plot, name path=UB,draw=none,  
  ]table [col sep=comma,x=year ,y=UB] {#1};
  \addplot [forget plot, name path=LB,draw=none  
  ]table [col sep=comma,x=year ,y=LB] {#1};
  \addplot[forget plot,#2,opacity=.175] fill between[of=UB and LB];
}

\begin{tikzpicture}[font=\bf\sffamily\fontsize{8}{8}\selectfont]
  \def\HGT{1.4in}
  \def\WDT{1.60in}
  \def\TEXTCOL{gray}
  \def\AXISCOL{gray}
  \def\COLTHETA{Cyan4}


  \node[] (A) at (0,0) {
    \begin{tikzpicture}[anchor=center]
      \def\datafile{Figures/ipol_smooth.csv}

      \tikzstyle{markerx}=[scale=.85,opacity=1,draw=black] 

      \pgfplotsset{
        colormap/Spectral,}
      
      \def\COLDIA{black}

      \begin{axis}[\AXISCOL,
        legend columns=1,
        legend style={text=black,anchor=south,at={(0.5,1)},inner sep=1pt,draw=none,fill opacity=1,align=right,text opacity=1,text=\TEXTCOL},
        width=\WDT,
        height=\HGT,
        axis on top=false,
        scaled ticks=false,
        scale only axis=true,
        major tick length=1pt,
        minor tick length=0pt,
        enlargelimits=false,
        enlarge y limits=0.10,
        enlarge x limits=0.050,
        axis line style={\AXISCOL!20, thick},
        grid=both,
        minor tick num=4,
        major grid style={opacity=.35,thick,\AXISCOL},
        minor grid style={opacity=.1,very thin,\AXISCOL},
        xticklabel style={yshift=-.02in,,font=\bf\sffamily},
        yticklabel style={xshift=0in,},
        ylabel style={align=center,yshift=-.175in,text=\TEXTCOL},
        xlabel=year,
        ylabel={q-distance},
        xlabel style={yshift=0in},
        y tick label style={rotate=0,/pgf/number format/fixed,/pgf/number format/precision=3,
          /pgf/number format/1000 sep = 
        },
        x tick label style={rotate=0,/pgf/number format/fixed,/pgf/number format/precision=0,/pgf/number format/1000 sep =},
        ]
        \addplot[
        ultra thick, opacity=.8,\COLTHETA,smooth,name path=AA,
        unbounded coords=discard,  
        ] table[col sep=comma,x=year,y=theta,
        ]{\datafile};
        \addlegendentry{polar separation}

        \addplot[,smooth, opacity=.8, very thick,\COLDIA,name path=AA, ,mark=none,mark options={scale=.85,opacity=.35},
        unbounded coords=discard,  
        ] table[col sep=comma,x=year,y=diameter_scaled]{\datafile};
        \addlegendentry{\EMB}
        
        \draw[dashed,\COLTHETA, ultra thick,opacity=1, fill=white] (axis cs:2004,\pgfkeysvalueof{/pgfplots/ymin})
        -- (axis cs:2004,\pgfkeysvalueof{/pgfplots/ymax})node [sloped,above,pos=.5,text=black,fill=white] {floor$\sim 2004$};

      \end{axis}
    \end{tikzpicture}};

  \node[anchor=west] (B) at ([xshift=.2in]A.east) {  \begin{tikzpicture}[anchor=center]
      \def\datafileAV{Figures/avpol.csv}
      \def\datafileNUM{Figures/numpol.csv}

      \tikzstyle{markerx}=[scale=.850,opacity=1,draw=black] 

      \pgfplotsset{
        colormap/Spectral,}
      
      \def\COLDIAAV{black}
      \def\COLDIANUM{Yellow4}

      \begin{axis}[\AXISCOL,
        colormap={reverse spectral}{
          indices of colormap={
            \pgfplotscolormaplastindexof{Spectral},...,0 of Spectral}
        },legend columns=1,
        legend style={text=black,anchor=south,at={(0.53,1.1)},inner sep=1pt,draw=none,fill opacity=1,align=right,text opacity=1,,text=\TEXTCOL},
        width=\WDT,
        height=\HGT,
        axis on top=false,
        scaled ticks=false,
        scale only axis=true,
        major tick length=1pt,
        minor tick length=0pt,
        enlargelimits=false,
        enlarge x limits=0.05,
        axis line style={\AXISCOL!20, thick},
        grid=both,
        minor tick num=4,
        major grid style={opacity=.35,thick,\AXISCOL},
        minor grid style={opacity=.1,very thin,\AXISCOL},
        xticklabel style={yshift=-.02in,text=\TEXTCOL},
        yticklabel style={xshift=0in,text=\TEXTCOL},
        ylabel style={align=center,yshift=-.05in,text=\TEXTCOL},
        xlabel=year,
        ylabel={average cluster separation},
        ymax=0.015,
        xlabel style={yshift=0in},
        y tick label style={rotate=0,/pgf/number format/fixed,/pgf/number format/precision=3,/pgf/number format/1000 sep = 
        },
        x tick label style={rotate=0,/pgf/number format/fixed,/pgf/number format/precision=0,/pgf/number format/1000 sep =},
        ]

        \addplot[,smooth, opacity=.7, thick,\COLDIAAV,name path=AA, ,mark=none,mark options={scale=.85,opacity=.35},
        unbounded coords=discard,  
        ] table[col sep=comma,x=year,y=mn]{\datafileAV};
        \drawcb{\datafileAV}{\COLDIAAV}
        \addlegendentry{average cluster separation}
        
        \draw[dashed,\COLDIANUM, ultra thick,opacity=1,fill=white] (axis cs:2000,\pgfkeysvalueof{/pgfplots/ymin}) -- (axis cs:2000,\pgfkeysvalueof{/pgfplots/ymax}) node [sloped,above,pos=.5,text=black,fill=white] {floor$\sim 2000$};

      \end{axis}
      \begin{axis}[\AXISCOL,
        colormap={reverse spectral}{
          indices of colormap={
            \pgfplotscolormaplastindexof{Spectral},...,0 of Spectral}
        },legend columns=1,
        legend style={text=black,anchor=south,at={(0.4,1)},inner sep=1pt,draw=none,fill opacity=1,align=right,text opacity=1,
          text=\TEXTCOL},
        width=\WDT,
        height=\HGT,
        axis on top=false,
        scaled ticks=false,
        scale only axis=true,
        major tick length=1pt,
        minor tick length=0pt,
        enlargelimits=false,
        enlarge x limits=0.05,
        axis line style={\AXISCOL!20, thick},
        grid,
        major grid style={opacity=.35,thick,\AXISCOL},
        xticklabel style={yshift=-.02in,text=\TEXTCOL},
        yticklabel style={xshift=0in,text=\TEXTCOL},
        ylabel={number of clusters},
        xlabel style={yshift=0in},ylabel near ticks, 
        ylabel style={align=center,yshift=.05in,xshift=-.05in,text=\TEXTCOL},
        ymax=8,
        y tick label style={rotate=0,/pgf/number format/fixed,/pgf/number format/precision=3,/pgf/number format/1000 sep = 
        },
        x tick label style={rotate=0,/pgf/number format/fixed,/pgf/number format/precision=0,/pgf/number format/1000 sep =},axis y line*=right,
        axis x line=none,
        ]
        \addplot[,smooth, opacity=.7, ultra thick,\COLDIANUM,name path=AA, ,mark=none,mark options={scale=.85,opacity=.35},
        unbounded coords=discard,  
        ] table[col sep=comma,x=year,y=mn]{\datafileNUM};
        \drawcb{\datafileNUM}{\COLDIANUM}
        \addlegendentry{number of  clusters}

      \end{axis}
    \end{tikzpicture}
  };


  \node[anchor=west] (W) at ([xshift=.1in]B.east) {
    \begin{tikzpicture}[anchor=center]
      \def\datafile{Figures/putative_normalized.csv}

      \tikzstyle{markerx}=[scale=.85,opacity=1,draw=black] 

      \pgfplotsset{
        colormap/Spectral,}
      
      \def\COLDIA{black}

      \begin{axis}[\AXISCOL,
        legend columns=2,
        legend style={text=black,anchor=south,at={(0.5,1)},inner sep=1pt,draw=none,fill opacity=1,align=right,text opacity=1,text=\TEXTCOL},
        width=\WDT,
        height=\HGT,
        axis on top=false,
        scaled ticks=false,
        scale only axis=true,
        major tick length=1pt,
        minor tick length=0pt,
        enlargelimits=false,
        enlarge y limits=0.1,
        enlarge x limits=0.05,
        axis line style={\AXISCOL!20, thick},
        grid=both,
        minor tick num=4,
        major grid style={opacity=.35,thick,\AXISCOL},
        minor grid style={opacity=.1,very thin,\AXISCOL},
        xticklabel style={yshift=-.02in,text=\TEXTCOL},
        yticklabel style={xshift=0in,text=\TEXTCOL},
        ylabel style={align=center,yshift=-.175in,text=\TEXTCOL},
        xlabel=year,
        ylabel={normalized value},
        xlabel style={yshift=0in},
        ylabel style={yshift=-.05in,text=\TEXTCOL},
        y tick label style={rotate=0,/pgf/number format/fixed,/pgf/number format/precision=3,/pgf/number format/1000 sep = 
        },
        x tick label style={rotate=0,/pgf/number format/fixed,/pgf/number format/precision=0,/pgf/number format/1000 sep =},
        ]
         \addplot[,smooth, opacity=.8, very thick,MidnightBlue!70,name path=AA, ,mark=none,mark options={scale=.85,opacity=.35},
        unbounded coords=discard,  
        ] table[col sep=comma,x index=0,y=rep_senate]{\datafile};
        \addlegendentry{GOP senate}

        \addplot[,smooth, opacity=.8, line width=1.5pt,,black,name path=AA, ,mark=none,mark options={scale=.85,opacity=.35},
        unbounded coords=discard,  
        ] table[col sep=comma,x=date,y=GNPUSD]{\datafile};
        \addlegendentry{GNP}

        \addplot[
        very thick, opacity=.8,IndianRed2,dashed,smooth,
        unbounded coords=discard,  
        ] table[col sep=comma,x index=0,y=sp500,
        ]{\datafile};
        \addlegendentry{S\&P 500 close}
        
        \addplot[
        thick, opacity=.8,,smooth,
        unbounded coords=discard,  only marks,mark=o,mark options={draw=SeaGreen4,fill=none,scale=.5,opacity=1},
        ] table[col sep=comma,x index=0,y=poverty,
        ]{\datafile};
        \addlegendentry{poverty}


      \end{axis}
    \end{tikzpicture}};



  \node[anchor=south west, align=left] (La) at ([xshift=0in]A.north west) {{\Large a.} Ideological polarization measures};

  \node[anchor=south west, align=left] (Lb) at ([xshift=0in]B.north west) {{\Large b.} Affective polarization measures};
  \node[anchor=south west, align=left] (Lc) at ([xshift=0in]W.north west) {{\Large c.} Selected economic variables};

  \def\WDTA{2.50in}
  \def\regdiameter{Figures/reg_diameter.csv}

  \node[anchor=north west,text=\TEXTCOL] (R) at ([yshift=-.60in]A.south west) {
    \includegraphics[width=.600\textwidth]{Figures/reg}
  };
  \def\ACOL{Yellow3}
  \def\ICOL{CadetBlue4}
  
  \node[anchor=north west,font=\bf\sffamily\fontsize{8}{8}\selectfont,] (X1) at ([xshift=0in,yshift=0.3in]R.north east) {
    \begin{tikzpicture}[anchor=center,font=\fontsize{7}{8}\selectfont,text=\TEXTCOL]
      \tikzstyle{tnode}=[
      circle,text width=.65in,
      inner sep=1pt,
      font=\bf\sffamily\fontsize{8}{8}\selectfont,
      text=black,
      fill=Linen,
      thick,draw=black!20,
      align=center,
      shading=ball,
      ball color=Linen,,text=\TEXTCOL!50!black,
      ]
      \tikzstyle{darr}=[-stealth',ultra thick,black]
      \def\YSFT{.1in}
      \node[tnode] (A) at (0,0) {GNP};
      \node[tnode,ball color=\ICOL!70,,anchor=center] (G) at ($(A)+(.6in,-2.1in)$){\EMB};
      \draw[darr,] (A) -- (G) node [pos=.15,left,xshift=-0in] {0.005};

      \node[tnode,ball color=\ACOL,anchor=center] (D) at ($(A)+(-1in,-.9in)$) {average\\cluster\\separation};
      \node[tnode,ball color=\ACOL,anchor=center] (E) at  ($(A)+(1in,-.9in)$) {optimal\\number of\\clusters};

      \node[tnode,ball color=\ICOL!70,anchor=center,align=center] (F) at ($(A)+(-.6in,-2.1in)$) { polar\\separation
      };

      \node[anchor=north,text=\ICOL!80!black,align=center,font=\fontsize{8}{8}\selectfont] (L1) at ([yshift=.150in]$(F.south)!.5!(G.south)$) {polarization\\measures};
      \node[anchor=center,fill=white, fill opacity=1,text opacity=1,text=\ACOL!70!black,align=center,font=\fontsize{8}{8}\selectfont] (L2) at ([yshift=-0.02in,xshift=0in]$(D)!.5!(E)$) {fragmentation\\measures};

      \node[anchor=south,font=\fontsize{8}{8}\selectfont,text=gray] (L0) at ([yshift=.1in]A.north) {Economic variables};

      \def\XFT{.5in}
      \def\YFTa{-.45in}
      \def\YFT{.8in}
      \def\YFTb{1.3in}
      \draw[fill=\ACOL,,thick,opacity=.2] ([xshift=-\XFT,yshift=-\YFTa]D.center) -- ([xshift=-\XFT,yshift=-\YFTa]E.center) -- ++(1in,-.2in) -- ++(-1.8in,0) -- ([xshift=-\XFT,yshift=-\YFTa]D.center) --cycle;
      
      \draw[fill=\ICOL,,thick,opacity=.2] ([xshift=-\XFT,yshift=-\YFT]D.center) -- ([xshift=-\XFT,yshift=-\YFT]E.center) -- ++(1in,-.2in) -- ++(-1.8in,0) -- ([xshift=-\XFT,yshift=-\YFT]D.center) --cycle;

      \draw[fill=lightgray,,thick,opacity=.2] ([xshift=-\XFT,yshift=\YFTb]D.center) -- ([xshift=-\XFT,yshift=\YFTb]E.center) -- ++(1in,-.2in) -- ++(-1.8in,0) -- ([xshift=-\XFT,yshift=\YFTb]D.center) --cycle;

      \draw[darr] (A) -- (D) node [pos=.1,left,xshift=-.05in] {0.005};
      \draw[darr] (A) -- (E) node [pos=.1,right,xshift=0.05in] {0.004};
      \draw[darr] (D) -- (F) node [pos=.35,left,xshift=-0in] {0.006};
      \draw[darr,opacity=.45] (D) -- (G) node [pos=.5,left,xshift=-0.15in,align=right,text opacity=.5] {0.003\\lag=3};
      \draw[darr] (E) -- (F) node [pos=.4,left,xshift=-0.02in] {0.009}; 
      \draw[darr,opacity=.35,align=left] (E) -- (G) node [pos=.5,right,xshift=0.05in,text opacity=.5] {0.03\\lag=3};

    \end{tikzpicture}
  };

  \node[anchor=north] (T1) at ([yshift=-.35in]X1.south) {
    \def\WDTm{1.2in}
    \def\HGTm{\WDTm}
\input{Figures/hmap2}
};
%

\node[anchor=south,align=left] (LR11) at ([yshift=0in,xshift=.2in]R.north) {
  \begin{tikzpicture}
\node[fill=Red1,draw=none,text width=.6in,align=center,inner sep=1pt,text height=.1in,font=\sffamily\fontsize{7}{6}\selectfont,rounded corners=5pt] (XXX) at (0,0) {significant};
  \end{tikzpicture}
};

  \node[anchor=south west,align=left] (LR) at ([yshift=0.3in]R.north west) {{\Large d.} Generalized Linear Model regession coefficients};
  
  \node[anchor=north west,align=left,font=\bf\sffamily\fontsize{8}{9}\selectfont] (LX1) at ([xshift=1.9in]$(LR.north west)!(Lb.west)!(LR.north east)$) {{\Large e.} Granger causality tests (p-values/lags shown)};

  \node[anchor=south west,align=left,font=\bf\sffamily\fontsize{8}{9}\selectfont] (LT1) at ([yshift=.050in,xshift=.5in]$(LX1.north west)!(T1.north west)!(LX1.south west)$)  {{\Large f.} Correlation: eco-politics \&  polarization};

\end{tikzpicture}

%% file: Figures/hmap2.tex
\begin{tikzpicture}

\begin{axis}[\AXISCOL,
axis background/.style={fill=white!89.8039215686275!black},
axis line style={white},
colorbar,
colorbar style={ylabel={}},
colormap={mymap}{[1pt]
  rgb(0pt)=(0,0,0.3);
  rgb(1pt)=(0,0,1);
  rgb(2pt)=(1,1,1);
  rgb(3pt)=(1,0,0);
  rgb(4pt)=(0.5,0,0)
},
point meta max=1.1,
point meta min=-1.1,
tick align=outside,
tick pos=left,
x grid style={white},
xmin=0, xmax=11,
xtick style={color=white!33.3333333333333!black},
xtick={0.5,1.5,2.5,3.5,4.5,5.5,6.5,7.5,8.5,9.5,10.5},
xticklabel style={rotate=90.0},
xticklabels={
  GDP,
  poverty,
  S\&P 500,
  GOP congress,
  GNIUSD,
  GNP,
  trade balance,
  polar sep,
  diameter,
  cluster sep,
  numclusters
},
y dir=reverse,
y grid style={white},
ymin=0, ymax=11,
ytick style={color=white!33.3333333333333!black},
ytick={0.5,1.5,2.5,3.5,4.5,5.5,6.5,7.5,8.5,9.5,10.5},
yticklabels={
  GDP,
  poverty,
  S\&P 500,
  GOP congress,
  GNIUSD,
  GNP,
  trade balance,
  polar sep,
  diameter,
  cluster sep,
  numclusters
}, width=\WDTm,
height=\HGTm,axis on top=false,
        scaled ticks=false,
        scale only axis=true, 
]
\addplot graphics [includegraphics cmd=\pgfimage,xmin=0, xmax=11, ymin=11, ymax=0] {Figures/hmap2-000.png};
\end{axis}

\end{tikzpicture}

%% file: Figures/europol.tex
\newcommand{\drawcb}[2]{\addplot [forget plot, name path=UB,draw=none,  
  ]table [col sep=comma,x=year ,y=ub] {#1};
  \addplot [forget plot, name path=LB,draw=none  
  ]table [col sep=comma,x=year ,y=lb] {#1};
  \addplot[forget plot,#2,opacity=.175] fill between[of=UB and LB];
}

\begin{tikzpicture}[font=\bf\sffamily\fontsize{8}{8}\selectfont]
  \def\HGT{1.4in}
  \def\WDT{1.80in}
  \def\WDTA{\WDT}
  \def\TEXTCOL{gray}
  \def\AXISCOL{gray}
  \def\COLTHETA{Cyan4}
  \def\DCOL{Blue2}
  \def\COLEPOL{Red1}
  \def\COLEPOLB{Red1!50}
  \def\GNICOL{MediumBlue!50}
  \def\GDPCOL{black}

  \pgfplotsset{/pgfplots/error bars/error bar style={thin,black!50},
    /pgfplots/error bars/error mark=none, 
  }

  \node[] (A) at (0,0) {
    \begin{tikzpicture}[anchor=center]
      \def\datafile{Figures/pdf.csv}

      \tikzstyle{markerx}=[scale=.7,opacity=.5,draw=\COLTHETA] 

      \pgfplotsset{
        colormap/Spectral,}

      \begin{axis}[\AXISCOL,
        legend columns=1,
        legend style={text=black,anchor=south,at={(0.5,1)},inner sep=1pt,draw=none,fill opacity=1,align=right,text opacity=1,text=\TEXTCOL},
        width=\WDT,
        height=\HGT,
        axis on top=false,
        scaled ticks=false,
        scale only axis=true,
        major tick length=1pt,
        minor tick length=0pt,
        enlargelimits=false,
        enlarge y limits=0,
        enlarge x limits=0.02,
        axis line style={\AXISCOL!20, thick},
        grid=both,
        ymax=.15,
        minor tick num=6,
        major grid style={opacity=.35,thick,\AXISCOL},
        minor grid style={opacity=.1,very thin,\AXISCOL},
        xticklabel style={yshift=-.02in,,font=\bf\sffamily},
        yticklabel style={xshift=0in,},
        ylabel style={align=center,yshift=-.0in,text=\TEXTCOL},
        xlabel=year,
        ylabel={q-distance},
        xlabel style={yshift=0in},
        y tick label style={rotate=0,/pgf/number format/fixed,/pgf/number format/precision=3,
          /pgf/number format/1000 sep = 
        },
        x tick label style={rotate=0,/pgf/number format/fixed,/pgf/number format/precision=0,/pgf/number format/1000 sep =},
        ]
        
        \addplot[
        only marks,
        thin,,name path=AA,
        mark=*,
        mark options={scale=.75,opacity=1,fill opacity=.5,fill=black,draw=white},
        unbounded coords=discard,  
        ] table[col sep=comma,x=year,y=polraw,
        ]{\datafile};
        \addlegendentry{\EMB}

        \addplot[forget plot,draw=none,error bars/.cd, y dir=both,y explicit] table[col sep=comma,x=year,
        y=polsmooth,
        y error plus expr=\thisrow{ub}-\thisrow{polsmooth},
        y error minus expr=\thisrow{polsmooth}-\thisrow{lb}]{\datafile};

        \addplot[,smooth, opacity=1,,very thick,\COLEPOL,name path=AA, ,mark=none,
        unbounded coords=discard,  
        ] table[col sep=comma,x=year,y=polsmooth]{\datafile};
        \addlegendentry{LOESS smoothing}


        \draw[\DCOL,thick] (axis cs:2013,\pgfkeysvalueof{/pgfplots/ymin}) -- (axis cs:2013,\pgfkeysvalueof{/pgfplots/ymax}) node [midway,sloped,left,above,pos=.8] {2013};

      \end{axis}
    \end{tikzpicture}};

  \node[anchor=south west] (B) at (A.south east) {
    \begin{tikzpicture}[anchor=center]
      \def\datafile{Figures/ecolpol.csv}

      \begin{axis}[\AXISCOL,
        legend columns=1,
        legend style={text=black,anchor=south,at={(0.5,1)},inner sep=1pt,draw=none,fill opacity=1,align=right,text opacity=1,text=\TEXTCOL},
        width=\WDTA,
        height=\HGT,
        axis on top=false,
        scaled ticks=false,
        scale only axis=true,
        major tick length=1pt,
        minor tick length=0pt,
        enlargelimits=false,
        enlarge x limits=0.050,
        axis line style={\AXISCOL!20, thick},
        grid=both,
        minor tick num=6,
        major grid style={opacity=.35,thick,\AXISCOL},
        minor grid style={opacity=.1,very thin,\AXISCOL},
        xticklabel style={yshift=-.02in,,font=\bf\sffamily},
        yticklabel style={xshift=0in,},
        ylabel style={align=center,yshift=-.0in,text=\TEXTCOL},
        xlabel=year,
        ylabel={q-distance},
        xlabel style={yshift=0in},
        y tick label style={rotate=0,/pgf/number format/fixed,/pgf/number format/precision=3,
          /pgf/number format/1000 sep = 
        },
        x tick label style={rotate=0,/pgf/number format/fixed,/pgf/number format/precision=0,/pgf/number format/1000 sep =},
        ymin=-3,
        ]
        
        \addplot[fill=\COLEPOLB,draw=none,
        ybar, bar width=2pt, area legend, opacity=.95,
        unbounded coords=discard,  
        ] table[col sep=comma,x=date,y=polSD,
        ]{\datafile};
        \addlegendentry{normalized \EMB}

        \addplot[draw=\GNICOL,
        smooth,mark=none,
        ultra thick,,,
        unbounded coords=discard,  
        ] table[col sep=comma,x=date,y=delGNI,
        ]{\datafile};
        \addlegendentry{normalized $\Delta$ GNI}

        \addplot[draw=\GDPCOL,
        smooth,mark=none,
        thick, dashed,,,
        unbounded coords=discard,  
        ] table[col sep=comma,x=date,y=delGDP,
        ]{\datafile};
        \addlegendentry{normalized $\Delta$ GDP}

        \node[fill=white,align=center,font=\sffamily\fontsize{6}{6}\selectfont] (LLL) at (axis cs:1998,-2) {
          $\theta$ dia. $\nrightarrow$ $\Delta$ GDP\\
          pval : 0.675\\
          $\Delta$ GDP $\nrightarrow$ $\theta$ dia.\\
          pval : 0.008      
          };

        \node[fill=white,align=center,font=\sffamily\fontsize{6}{6}\selectfont] (LLL) at (axis cs:1998,2.5) {
          Corr. $\Delta$ GNI : $\theta$ dia. \\
          $\approx 0.27$
          };


        \draw[\DCOL,thick] (axis cs:2013,\pgfkeysvalueof{/pgfplots/ymin}) -- (axis cs:2013,\pgfkeysvalueof{/pgfplots/ymax}) node [midway,sloped,left,above,pos=.8] {2013};

      \end{axis}
    \end{tikzpicture}
  };

 \tikzset{
   dst/.style={
            color of colormap={#1},
        },
    }
  \node[anchor=south west] (C) at (B.south east) {

    \begin{tikzpicture}[anchor=center]
      \def\datafile{Figures/eurodist.csv}
      \def\datafileA{Figures/meaneurodist.csv}

      \begin{axis}[\AXISCOL,
        legend columns=1,
        legend style={text=black,anchor=south,at={(0.5,1)},inner sep=1pt,draw=none,fill opacity=1,align=right,text opacity=1,text=\TEXTCOL},
        width=\WDTA,
        height=\HGT,
        axis on top=false,
        scaled ticks=false,
        scale only axis=true,
        major tick length=1pt,
        minor tick length=0pt,
        enlargelimits=false,
        axis line style={\AXISCOL!20, thick},
        grid=both,
        minor tick num=6,
        major grid style={opacity=.35,thick,\AXISCOL},
        minor grid style={opacity=.1,very thin,\AXISCOL},
        xticklabel style={yshift=-.02in,,font=\bf\sffamily},
        yticklabel style={xshift=0in,},
        ylabel style={align=center,yshift=-.0in,text=\TEXTCOL},
        xlabel={\% of pre-reconstriction masking error},
        ylabel={probability density},
        xlabel style={yshift=0in},
        y tick label style={rotate=0,/pgf/number format/fixed,/pgf/number format/precision=3,
          /pgf/number format/1000 sep = 
        },
        x tick label style={rotate=0,/pgf/number format/fixed,/pgf/number format/precision=0,/pgf/number format/1000 sep =},
        colormap/summer,
        xmin=-.001,
        ]

        \pgfplotsinvokeforeach{1,...,161}{
          \addplot[
          forget plot,
        thick,
        opacity=.25,
        unbounded coords=discard, dst=\the\numexpr#1*6\relax,
        ] table[col sep=comma,x=X,y expr=\thisrowno{#1},
        ]{\datafile};
      }
       \addplot[draw=black, 
        ultra thick,
        opacity=.95,
        unbounded coords=discard, black,
        ] table[col sep=comma,x=X,y expr=\thisrowno{1},
        ]{\datafileA};
        \addlegendentry{mean post reconstruction error}

        \draw[gray,thick,dashed ] (axis cs:39.1,\pgfkeysvalueof{/pgfplots/ymin}) -- (axis cs:39.1,\pgfkeysvalueof{/pgfplots/ymax})  node (XXX)  [font=\sffamily\fontsize{6}{6}\selectfont,midway,right,above,pos=.85,xshift=.3in,align=center] {mean:\\39.1};

        \draw[-latex',very thick] ([xshift=.05in]XXX.west) -- ++(-.2in,0);
        
       \draw[gray,thick,dashed ] (axis cs:75,\pgfkeysvalueof{/pgfplots/ymin}) -- (axis cs:75,\pgfkeysvalueof{/pgfplots/ymax}) node [font=\sffamily\fontsize{6}{6}\selectfont,midway,sloped,left,above] {97.6\% of subjects};

       \draw[gray,thick,dashed ] (axis cs:100,\pgfkeysvalueof{/pgfplots/ymin}) -- (axis cs:100,\pgfkeysvalueof{/pgfplots/ymax}) node [font=\sffamily\fontsize{6}{6}\selectfont,midway,sloped,left,above] {99.5\% of subjects};

      \end{axis}
    \end{tikzpicture}
  };

\node[anchor=north,fill=white,fill opacity=.1] (CB) at ([xshift=.65in,yshift=-.15in]C.north) {
  \begin{tikzpicture}[opacity=1]
    \begin{axis}[\AXISCOL,
    hide axis,
    scale only axis,
    height=0pt,
    width=0pt,
    colormap/summer,
    colorbar horizontal,
    point meta min=1,
    point meta max=100,
    colorbar style={
      draw=none,
        width=.5in,height=.1in,,
        xtick={1,100},
        xticklabels={1970,2022},
    }]
    \addplot [draw=none] coordinates {(0,0)};
\end{axis}
\end{tikzpicture}
};

\node[anchor=north west] (D) at ([yshift=-.3in]A.south west)
{
\def\datafile{Figures/resacc_euimage.csv}
\begin{tikzpicture}[opacity=1]
  \begin{axis}[legend columns=2,
        legend style={text=black,anchor=south,at={(0.5,1)},inner sep=1pt,draw=none,fill opacity=1,align=right,text opacity=1,text=\TEXTCOL},
        width=6in,height=.5in,
        axis on top=false,
        scaled ticks=false,
        scale only axis=true,
        major tick length=1pt,
        minor tick length=0pt,
        enlargelimits=false,
        enlarge y limits=0,
        enlarge x limits=0.02,
        axis line style={\AXISCOL!20, thick},
        grid=both,
        minor tick num=2,
        major grid style={opacity=.35,thick,\AXISCOL},
        minor grid style={opacity=.1,very thin,\AXISCOL},
        xticklabel style={yshift=-.02in,,font=\bf\sffamily},
        yticklabel style={xshift=0in,},
        ylabel style={align=center,yshift=-.0in,xshift=-.27in,text=\TEXTCOL},
        xlabel=time,
        ylabel={accuracy},
        xlabel style={yshift=-.5in},
        \AXISCOL,date ZERO=2012-11-03,
    xmin=2012-10-03,
    xmax=2019-01-01,
    ymin=0.2,ymax=1,
xticklabel style={rotate=90},
    date coordinates in=x,]
    \addplot [ybar, bar width=3pt, fill=black, area legend] table [col sep=comma,y=acc_q,x=beg] {\datafile};
    \addlegendentry{\LSM-based prediction}
    \addplot [ybar, bar width=3pt, fill=black!10, area legend] table [col sep=comma,y=acc_r,x=beg] {\datafile};
    \addlegendentry{random prediction}
    
\draw[Orchid4,semithick,dashed ] (axis cs:2012-10-03,.767) -- (axis cs:2019-01-01,.7670) node [font=\sffamily\fontsize{6}{6}\selectfont,midway,sloped,left,above] {76.9\%};

  \end{axis}
\end{tikzpicture}
  };

\node[fill=SeaGreen2,anchor=north west,text width=.5in,label={[align=center,text=gray]90:possible\\responses}] (X1) at ([yshift=-.2in,xshift=.2in]D.north east) {Very positive};
\node[fill=gray,anchor=north,text width=.5in] (X1) at (X1.south) {Neutral};
\node[fill=IndianRed1,anchor=north,text width=.5in] (X1) at (X1.south) {Very negative};

\node[anchor=south west] (L1) at ([yshift=.15in]A.north west) {{\Large a.} polarization in Eurobarometer data};
\node[anchor=south west] (L2) at ($(L1.south)!(B.west)!(L1.south west)$) {{\Large b.} economic indicators vs EU polarization};
\node[anchor=south west] (L3) at ($(L1.south)!(C.west)!(L1.south west)$) {{\Large c.} out-of-sample opinion reconstruction (EU) };
\node[anchor=south west] (L4) at ($(L1.south west)!(D.north west)!(L1.north west)$) {{\Large d.} Out of sample 3-way prediction of opinion on ``EU IMAGE - POSITIVE/NEGATIVE'' in Eurobarometer surveys};

\end{tikzpicture}

%% file: Figures/demog.tex
\begin{tikzpicture}[font=\bf\sffamily\fontsize{8}{8}\selectfont]
  \def\HGT{1.9in}
  \def\WDT{.7in}
  \def\TEXTCOL{gray}
  \def\AXISCOL{gray}
   \def\COLD{gray}
   \def\COLCG{Purple1!50}
 \def\COLTHETA{SeaGreen1}
   \def\COLTHETAB{Yellow3}
 \def\COLTHETAR{DodgerBlue3}
   \def\COLD{black}
   \def\XAC{IndianRed1}
      \def\XBC{Red4}
   \def\XCC{black}

  \node[label={[]-90:feature importance}] (N1) at (0,0) {
    \begin{tikzpicture}
      \pgfplotstableread[col sep=comma]{Figures/plotdata/demogAnormalized.csv}\datafile
       \pgfplotstableread[col sep=comma]{Figures/plotdata/demogavg.csv}\datafileX
     \begin{groupplot}[
        group style={
          group size=8 by 1, 
          vertical sep=0.2in, 
          horizontal sep=.05in, 
        },
        width=\WDT,
        height=\HGT,
        axis on top=false,
        scaled ticks=false,
        scale only axis=true,
               xmin=-0.0010,
 major tick length=1pt,
        minor tick length=0pt,      x tick label style={rotate=0,/pgf/number format/fixed,/pgf/number format/precision=2,
          /pgf/number format/1000 sep = 
        },
        ]
        \pgfplotsset{
          xtick={0,0.5,1},
        } 
        
        \nextgroupplot[
        title=abany, 
        ytick=data, 
        yticklabels from table={\datafile}{var}, 
        xbar, 
        bar width=0.2cm, 
                xmin=-0.001,
enlargelimits=true,
        ]
        \addplot[
        fill=\COLTHETA,
        ] table [
        x=abany, 
        y expr=\coordindex, 
        ] {\datafile};

        \nextgroupplot[
        title=grass, 
        ytick=data, 
        yticklabels from table={\datafile}{var}, 
        xbar, 
        bar width=0.2cm, 
        enlargelimits=true,
        ytick=\empty, 
        yticklabel style={/pgf/number format/assume math mode}, 
               xmin=-0.0010,
 ytick=\empty, 
        yticklabel style={/pgf/number format/assume math mode}, 
        ]
        \addplot[
        fill=\COLTHETA,
        ] table [
        x=grass, 
        y expr=\coordindex, 
        ] {\datafile};

        \nextgroupplot[
        title=gunlaw, 
        ytick=data, 
        yticklabels from table={\datafile}{var}, 
        xbar, 
        bar width=0.2cm, 
        enlargelimits=true,
                xmin=-0.001,
ytick=\empty, 
        yticklabel style={/pgf/number format/assume math mode}, 
        ]
        \addplot[
        fill=\COLTHETA,
        ] table [
        x=gunlaw, 
        y expr=\coordindex, 
        ] {\datafile};

        \nextgroupplot[
        title=reliten, 
        ytick=data, 
        yticklabels from table={\datafile}{var}, 
        xbar, 
        bar width=0.2cm, 
        enlargelimits=true,
               xmin=-0.001,
 ytick=\empty, 
        yticklabel style={/pgf/number format/assume math mode}, 
        ]
        \addplot[
        fill=\COLTHETA,
        ] table [
        x=reliten, 
        y expr=\coordindex, 
        ] {\datafile};

        \nextgroupplot[
        title=pray, 
        ytick=data, 
        yticklabels from table={\datafile}{var}, 
        xbar, 
        bar width=0.2cm, 
        enlargelimits=true,
               xmin=-0.001,
 ytick=\empty, 
        yticklabel style={/pgf/number format/assume math mode}, 
        ]
        \addplot[
        fill=\COLTHETA,
        ] table [
        x=pray, 
        y expr=\coordindex, 
        ] {\datafile};

        \nextgroupplot[
        title=taxrich, 
        ytick=data, 
        yticklabels from table={\datafile}{var}, 
        xbar, 
        bar width=0.2cm, 
        enlargelimits=true,
                xmin=-0.001,
ytick=\empty, 
        yticklabel style={/pgf/number format/assume math mode}, 
        ]
        \addplot[
        fill=\COLTHETA,
        ] table [
        x=taxrich, 
        y expr=\coordindex, 
        ] {\datafile};

        \nextgroupplot[
        title=conlabor, 
        ytick=data, 
        yticklabels from table={\datafile}{var}, 
        xbar, 
        bar width=0.2cm, 
        enlargelimits=true,
        ytick=\empty, 
              xmin=-0.001,
  yticklabel style={/pgf/number format/assume math mode}, 
        ]
        \addplot[
        fill=\COLTHETA,
        ] table [
        x=conlabor, 
        y expr=\coordindex, 
        ] {\datafile};

        \nextgroupplot[
        xshift=.50in,
        title=average, 
        ytick=data, 
        yticklabels from table={\datafileX}{var}, 
        xbar, 
        bar width=0.2cm, 
        enlargelimits=true,
        xmin=-0.001,
        ]
        \addplot[
        fill=\COLTHETAR,
        ] table [
        x=0, 
        y expr=\coordindex, 
        ] {\datafileX};
        
      \end{groupplot}  
    \end{tikzpicture}};

  \node[anchor=north west] (N2) at ([yshift=-.5in,xshift=-.2in]N1.south west) {
    \def\HGT{4.68in}
    \def\WDT{1.5in}

    \begin{tikzpicture}
       \pgfplotstableread[col sep=comma]{Figures/plotdata/dfvaravpc.csv}\datafileA
     \pgfplotstableread[col sep=comma]{Figures/plotdata/dftimeav.csv}\datafileT
      \pgfplotstableread[col sep=comma]{Figures/plotdata/demogvarav.csv}\datafile
      \begin{groupplot} [
        group style={
          group size=3 by 1, 
          vertical sep=0.2in,
          horizontal sep=.5in, 
        },
        xbar,
        width=\WDT,
        height=\HGT,
        axis on top=false,
        scaled ticks=false,
        scale only axis=true,
        major tick length=1pt,
        minor tick length=0pt,
        x tick label style={rotate=0,/pgf/number format/fixed,/pgf/number format/precision=2,
          /pgf/number format/1000 sep = 
        },
        ]

        \nextgroupplot[
              bar width=5pt, 
  title={}, 
        ytick=data, 
        yticklabels from table={\datafileA}{Target}, 
        enlargelimits=.020,
        ]
        \addplot[
        fill=\COLTHETAR,draw=none,
        ] table [
        x=delta, 
        y expr=\coordindex, 
        ] {\datafileA};


        \nextgroupplot[area legend,legend style={text=black,anchor=south,at={(1,0.7)},inner sep=1pt,draw=none,fill opacity=1,align=right,text opacity=1,text=\TEXTCOL},
              bar width=3.60pt, 
  title={}, 
        ytick=data, 
        yticklabels from table={\datafileT}{YR}, 
        enlargelimits=.020,        axis on top=false,
        ]
        \addplot[
        fill=\COLCG,draw=none,
        ] table [
        x=Accuracy, 
        y expr=\coordindex, 
        ] {\datafileT};
        \addplot[
        fill=\COLD,draw=none,
        ] table [
        x=dACC, 
        y expr=\coordindex, 
        ] {\datafileT};

        \addlegendentry{demog. + \texttt{opinion}}
        \addlegendentry{demography}

      \end{groupplot}  
    \end{tikzpicture}
  };

  \node[anchor=north west] (N3) at ([xshift=-.5in,yshift=0in]N2.north east) {
     \def\HGT{1.4in}
  \def\WDT{.7in}
    \pgfplotstableread[col sep=comma]{Figures/plotdata/demoperf.csv}\datafilePP

    \pgfplotstableread[col sep=comma]{Figures/plotdata/grasspres162018.csv}\datafileW
    \begin{tikzpicture}[anchor=center]
\begin{groupplot} [
        group style={
          group size=1 by 3, 
          vertical sep=0.65in,
          horizontal sep=.5in, 
        },
        xbar,
        width=\WDT,
        height=\HGT,
        axis on top=false,
        scaled ticks=false,
        scale only axis=true,
        major tick length=1pt,
        minor tick length=0pt,
        x tick label style={rotate=0,/pgf/number format/fixed,/pgf/number format/precision=2,
          /pgf/number format/1000 sep = 
        },
        ]
        
        \nextgroupplot[title style={align=left},
              bar width=5pt, 
  title={ }, 
        ytick=data, 
        yticklabels from table={\datafileW}{Target}, 
        enlargelimits=.05,
        ]
        \addplot[
        fill=\COLCG,draw=none,
        ] table [
        x=mw, 
        y expr=\coordindex, 
        ] {\datafileW};

        \nextgroupplot[title style={align=left,xshift=.2in},
              bar width=5pt, 
  title={{\large e.}  Demographic feature importance\\ (\texttt{PRES16} 2018)}, 
        ytick=data, 
        yticklabels from table={\datafileW}{Target}, 
        enlargelimits=true,
        ]
        \addplot[
        fill=\COLCG,draw=none,
        ] table [
        x=mwpres16, 
        y expr=\coordindex, 
        ] {\datafileW};

  \nextgroupplot[yshift=.2in,title style={align=left}, area legend,legend style={text=black,anchor=south,at={(1.7,.25)},inner sep=1pt,draw=none,fill opacity=1,align=right,text opacity=1,text=\TEXTCOL},
              bar width=5pt, 
  title={{\large f.}  Performance comparsons}, 
        ytick=data, 
        yticklabels from table={\datafilePP}{var}, 
        enlargelimits=.6,height=.750in,
        ]
        \addplot[
        fill=\XAC,draw=none,
        ] table [
        x={grass(AUC)}, 
        y expr=\coordindex, 
        ] {\datafilePP};

       \addplot[
        fill=\XBC,draw=none,
        ] table [
        x={press16(AUC)}, 
        y expr=\coordindex, 
        ] {\datafilePP};

       \addplot[
        fill=\COLTHETAR,draw=none,
        ] table [
        x={average(accuracy)}, 
        y expr=\coordindex, 
        ] {\datafilePP};

\addlegendentry{grass (AUC)}
     \addlegendentry{pres16 (AUC)}
        \addlegendentry{avg. (accuracy)}

      \end{groupplot}  
\end{tikzpicture}
    };

    \node [anchor=south west] (L1) at ([yshift=-.05in]N1.north west) {{\large a.} Relative  importances between the opinion-based predictor and demographic features in predicting GSS variables};
    \node [anchor=south west,align=left] (L2) at ([yshift=0in,xshift=.2in]N2.north west) {{\large b.}  Average accuracy boost\\from opinion variable};
    \node [anchor=south west,align=left] (L3) at ([,xshift=2.5in,yshift=0in]N2.north west) {{\large c.}  Average accuracy over time\\ (demography vs opinion variable added};

 \node [anchor=south west,align=left] (L4) at ([,xshift=4.95in,yshift=0in]N2.north west) {{\large d.} Demographic feature importance\\ (\texttt{grass} 2018)};

\end{tikzpicture}

%% file: Figures/algo.tex
\begin{algorithm*}[!ht]
    \KwData{Baseline \HD{probability} $\mu$, Qnet $\Phi^P$, opinion vector  $x$}
    \KwResult{opinion vector $x'$}
    \tcc{\textcolor{PineGreen}{\textbf{choose item index to perturb}}}
    Choose $i$ with probability $\mu_i$\; 
 \tcc{\textcolor{PineGreen}{\textbf{choose new response for item  at index}}}
    Choose $\sigma \in \Sigma_i$ with probability $\Phi^P_i\vert_\sigma$\;
    \tcc{\textcolor{PineGreen}{\textbf{update opinion vector}}}
    $x_i \leftarrow \sigma$\;
    \Return $x$\;
    \caption{Q-sampling ($\zeta(x,\Phi^P,\mu)$)}
    \label{alg:Qsampling}
\end{algorithm*}

  

%% file: extfiguresandtables.tex
\begin{table*}[!ht]
  \centering
  \captionN{Database characteristics}\label{tabchar}
  \input{Figures/databasechar}
\end{table*}
\ifFIGS
\begin{figure*}[!ht]
  \def\FIGNAME{qgraph}
  \tikzexternalenable
  \tikzsetnextfilename{\FIGNAME}
  \centering

  \iftikzX
\input{Figures/qgraph}
  \else \includegraphics[width=0.83\textwidth]{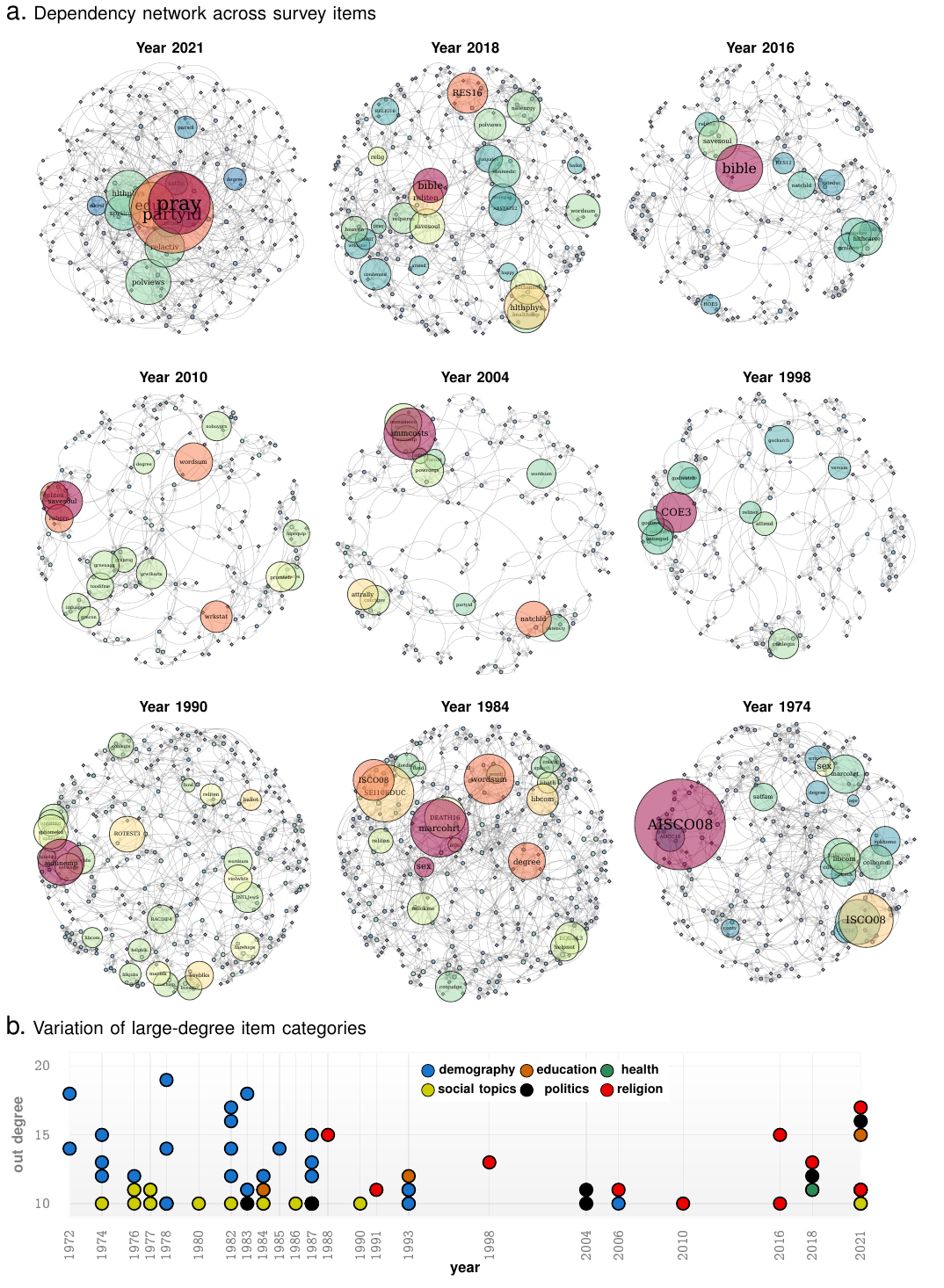}
  \fi
  \vspace{-10pt}
  
 \captionN{\textbf{Emergent dependency graphs for selected time-periods.} Panel \textbf{a} \LSM{s} inferred with GSS response data for each year result in a forest of conditional inference trees, which induce the year-specific dependency graphs shown here. A directed edge from GSS variable A to variable B implies that the conditional inference tree predicting B uses A as a feature. Nodes in the graphs shown here are GSS variables, and their size and color scaling represent out-degree: the larger a node, the more variables this node affects significantly. Panel \textbf{b} illustrates how the composition of the set of high out-degree variables changes over time, with demographic characterization of the participants and opinions on social topics replaced with religious beliefs and political opinions in more recent times.  We note that the maximum out-degree of the nodes seems to reflect the state of societal polarization, which we infer to be low in the late 90s and early 2000s.  }\label{figqgraph}

\end{figure*}
\else
\refstepcounter{figure}\label{figqgraph}
\fi
\ifFIGS
\begin{figure*}[!ht]
  \def\FIGNAME{embedplots}
  \tikzexternalenable
  \tikzsetnextfilename{\FIGNAME}
  \centering
  
   \iftikzX
   \input{Figures/embedplot}
   \else \includegraphics[width=0.85\textwidth]{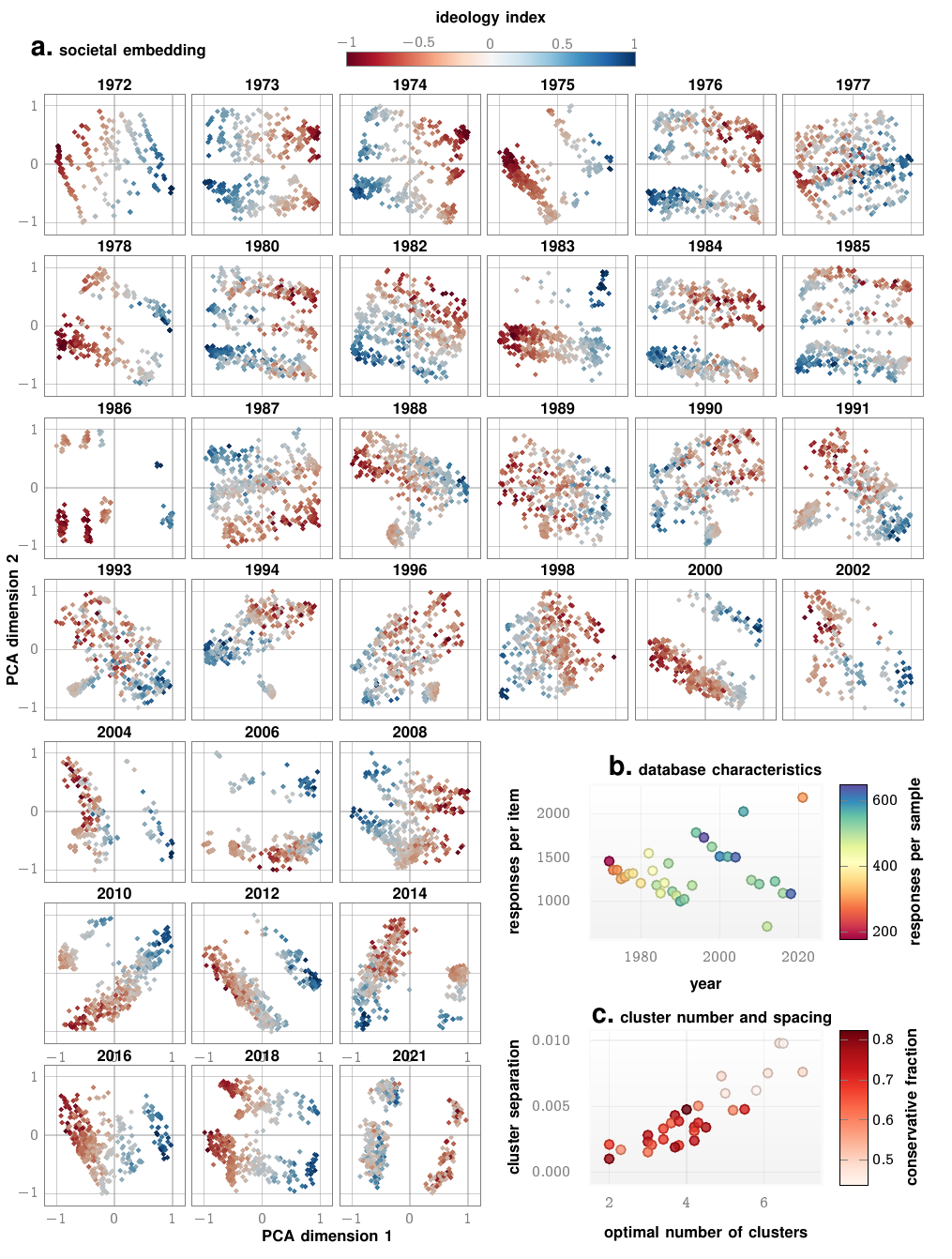}
   \fi
   \vspace{-7pt}
   
 \captionN{\textbf{Visualization of societal embedding via \LSM-distance.} Panel \textbf{a}. Year-specific distance matrices obtained by computing pairwise distance between individual participants in the GSS surveys mapped into a 2D plane using first a Sippl embedding (converting a distance matrix to a minimal-error high-dimensional embedding), followed by a PCA construction (mapping a high-dimensional emedding to a 2D embedding). Each data point corresponds to an individual participant and represents their opinion vector in this embedding. Color scale corresponds to the ideology index of their opinion vector, which ranges from red (conservative, closer to the conservative pole, which has an ideology index of -1) to blue (liberal, closer to the liberal pole, which has an ideology index of 1). Panel \textbf{b} shows that the embedding produces distinct clusters, and the average spacing between clusters seems to increase linearly with optimal number (optimized by minimizing the Bayesian Information Criterion (BIC))  of clusters in any year.}\label{figembedplot}

\end{figure*}
\else
\refstepcounter{figure}\label{figembedplot}
\fi


   

\begin{table*}[!ht]
  \captionN{Reconstruction example (2018, subject number 706)}\label{tabrecon20180}
    \fontsize{7}{7}\selectfont

\input{Figures/recon0.tex}
\end{table*}
\begin{table*}[!ht]
\captionN{Reconstruction example (2018, subject number 1040)}\label{tabrecon20181}
  \fontsize{7}{7}\selectfont
\input{Figures/recon1.tex}
\end{table*}
\begin{table*}[!ht]
\captionN{Reconstruction example (2018, subject number 1297)}\label{tabrecon20182}
  \fontsize{7}{7}\selectfont
\input{Figures/recon2.tex}
\end{table*}
\begin{table*}[!ht]
\captionN{Reconstruction example (2016, subject number 354)}\label{tabrecon20160}
  \fontsize{7}{7}\selectfont
\input{Figures/recon20160.tex}
\end{table*}
\begin{table*}[!ht]
\captionN{Reconstruction example (2008, subject number 1909)}\label{tabrecon20080}
  \fontsize{7}{7}\selectfont
\input{Figures/recon20080.tex}
\end{table*}
\begin{table*}[!ht]
\captionN{Reconstruction example with  poor reconstruction performance (2008, subject number 1076)$^\star$}\label{tabreconbad2008B2}
  \fontsize{7}{7}\selectfont
\input{Figures/reconbad20082.tex}

\flushleft
$^\star$ Probability of getting worse reconstruction is less than 12\%
\end{table*}

  

\begin{table*}[!ht]
  \captionN{Polar vectors used to identify ideologival leaning to race/gender insensitivity or views that fail to promote social equality}\label{tabpres16}
  \fontsize{8}{8}\selectfont
\input{Figures/pres16polar}

\end{table*}
\ifFIGS
\begin{figure*}[!ht]
 \def\FIGNAME{pvaly}
  \tikzexternalenable
  \tikzsetnextfilename{\FIGNAME}
  \centering
   \iftikzX
   \input{Figures/pval}
    \else \includegraphics[width=0.9\textwidth]{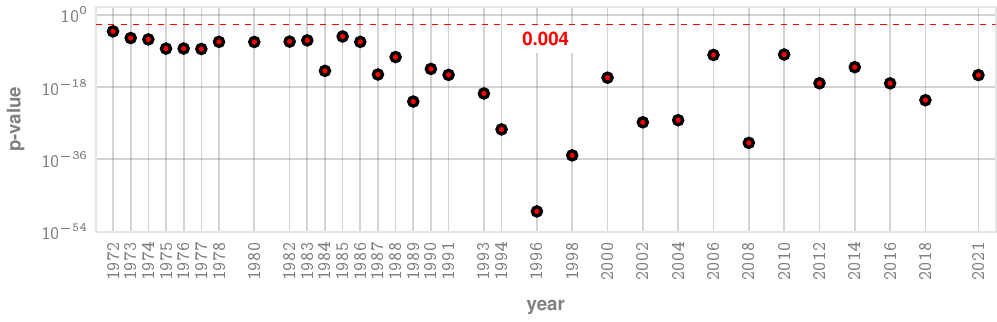}
    \fi
    \vspace{-10pt}
     \captionN{The null hypothesis that a random selection of responses can generate the observed responses is rejected in every year with \textit{p}-values as shown above. Here we approximate the multinomial distribution for a varying number of possible responses to the query items with the \textit{p}-values.}\label{figpval}
\end{figure*}
\else
\refstepcounter{figure}\label{figpval}
\fi

%% file: Figures/databasechar.tex
\begin{tabular}{R{2in}L{1in}R{1in}}\hline
characteristics&eurobarometer&GSS\\ mean  no.  of  items &500.33&707.0\\ mean  no.  of  subjects &20307.37&1993.45\\ total  no.  of  subjects &3980244&65784\\ total  no.  of  surveys  considered &196&33\\ begin  date &1962-01-31&1972\\ end  date &2021-02-12&2021\\\hline\end{tabular}

%% file: Figures/recon0.tex
\begin{tabular}{R{.5in}L{3in}R{1.2in}L{1.2in}}\hline
 item & description & true & reconstructed \\\hline
 abany & abortion  should  be  legal  if  mother  wants  it  for  any  reason & yes & yes \\\hline
 abdefect & abortion  should  be  legal  if  there  is  a  strong  chance  of  serious  defect  in  baby & yes & yes \\\hline
abpoor& abortion  should  be  legal  if    family  has  a  very  low  income  and  cannot  afford  any  more  children & yes & yes \\\hline
abpoorw& wrong  for  woman  to  get  abortion  if  low  income & not  wrong  at  all & not  wrong  at  all \\\hline
 abrape & abortion  should  be  legal  if  mother  pregnant  by  rape & yes & no \\\hline
 absingle & abortion  should  be  legal  if  mother  is  not  married  and  does  not  want  to  marry  the  man & yes & yes \\\hline
 colcom & communist  allowed  to  teach  in  a  college & not  fired & fired \\\hline
 colmil & militarists  be  allowed  to  teach  in  a  college  or  university & allowed & allowed \\\hline
 godchnge & which  best  describes  your  beliefs  about  god & believe  now,  always  have & believe  now,  didn't  used  to \\\hline
 gunlaw &   require  a  person  to  obtain  a  police  permit  before  he  or  she  could  buy  a  gun &favor&favor\\\hline
 intmil & interest  in  issues  about  military  and  defense  policy & moderately  interested & moderately  interested \\\hline
 libhomo & book  in  favor  of  homosexuality  allowed  in  public  library & not  remove & not  remove \\\hline
 owngun & have  in  your  home  any  guns  or  revolvers & no & no \\\hline
 pillok & birth  control  should  be  available  to  teenagers  between  the  agesof  14  and  16  if  their  parents  do  not  approve & strongly  agree & strongly  agree \\\hline
 prayer & Bible  prayer  in  public  schools & disapprove & disapprove \\\hline
 prayfreq & about  how  often  do  you  pray & about  once  a  month & every  week \\\hline
 religcon & religions  bring  more  conflict  than  peace & not  agree/dsagre & agree \\\hline
 religint & people  with  very  strong  religious  beliefs  are  often  too  intolerant  of  others & not  agree/dsagre & not  agree/dsagre \\\hline
 shotgun & own  a  shotgun & no & no \\\hline
 spkmil & militarists  allowed  to  make  a  speech  in  your  community & allowed & allowed \\\hline
\hline\end{tabular}

%% file: Figures/recon1.tex
\begin{tabular}{R{.5in}L{3in}R{1.2in}L{1.2in}}\hline
 item & description & true & reconstructed \\\hline
 abany & abortion  should  be  legal  if  mother  wants  it  for  any  reason & yes & yes \\\hline
 abdefect & abortion  should  be  legal  if  there  is  a  strong  chance  of  serious  defect  in  baby & yes & yes \\\hline
 abnomore & abortion  legal  if  mother  does  not  want  any  more  children & no & no \\\hline
abpoor& abortion  should  be  legal  if    family  has  a  very  low  income  and  cannot  afford  any  more  children & no & no \\\hline
abpoorw& wrong  for  woman  to  get  abortion  if  low  income & always  wrong & not  wrong  at  all \\\hline
 abrape & abortion  should  be  legal  if  mother  pregnant  by  rape & yes & yes \\\hline
 absingle & abortion  should  be  legal  if  mother  is  not  married  and  does  not  want  to  marry  the  man & no & yes \\\hline
 colmil & militarists  be  allowed  to  teach  in  a  college  or  university & allowed & allowed \\\hline
comfort& practicing  a  religion  helps  people  to  gain  comfort  in  times  of  trouble  and  sorrow & agree & agree \\\hline
 godchnge & which  best  describes  your  beliefs  about  god & believe  now,  always  have & believe  now,  always  have \\\hline
 gunlaw &   require  a  person  to  obtain  a  police  permit  before  he  or  she  could  buy  a  gun &favor&favor\\\hline
 libhomo & book  in  favor  of  homosexuality  allowed  in  public  library & not  remove & not  remove \\\hline
 libmil & allow  militarists  book  in  library & not  remove & not  remove \\\hline
 libmslm & allow  anti-american  muslim  clergymen's  books  in  library & not  remove & not  remove \\\hline
 owngun & have  in  your  home  any  guns  or  revolvers & yes & no \\\hline
 pillok & birth  control  should  be  available  to  teenagers  between  the  agesof  14  and  16  if  their  parents  do  not  approve & strongly  agree & strongly  disagree \\\hline
 prayfreq & about  how  often  do  you  pray & several  times  a  week & several  times  a  week \\\hline
 rowngun & own  a  gun & no & no \\\hline
 shotgun & own  a  shotgun & yes & no \\\hline
spkcom& communist  allowed  to  make  a  speech  in  your  community & allowed & allowed \\\hline
\hline\end{tabular}

%% file: Figures/recon2.tex
\begin{tabular}{R{.5in}L{3in}R{1.2in}L{1.2in}}\hline
 item & description & true & reconstructed \\\hline
 abany & abortion  should  be  legal  if  mother  wants  it  for  any  reason & no & yes \\\hline
 abhlth & abortion  should  be  legal  if  mother's  own  health  is  seriously  endangered  by  the  pregnancy & yes & no \\\hline
 abnomore & abortion  legal  if  mother  does  not  want  any  more  children & no & no \\\hline
abpoor& abortion  should  be  legal  if    family  has  a  very  low  income  and  cannot  afford  any  more  children & no & no \\\hline
abpoorw& wrong  for  woman  to  get  abortion  if  low  income & always  wrong & always  wrong \\\hline
 abrape & abortion  should  be  legal  if  mother  pregnant  by  rape & no & no \\\hline
 colcom & communist  allowed  to  teach  in  a  college & not  fired & not  fired \\\hline
 godchnge & which  best  describes  your  beliefs  about  god & believe  now,  always  have & believe  now,  always  have \\\hline
 gunlaw &   require  a  person  to  obtain  a  police  permit  before  he  or  she  could  buy  a  gun &favor&favor\\\hline
 libcom & communist  books  allowed  in  your  public  library & not  remove & not  remove \\\hline
 libmil & allow  militarists  book  in  library & not  remove & not  remove \\\hline
 pillok & birth  control  should  be  available  to  teenagers  between  the  agesof  14  and  16  if  their  parents  do  not  approve & strongly  disagree & disagree \\\hline
pray& about  how  often  do  you  pray & once  a  day & several  times  a  day \\\hline
 prayer & Bible  prayer  in  public  schools & disapprove & approve \\\hline
 prayfreq & about  how  often  do  you  pray & every  week & several  times  a  week \\\hline
 religcon & religions  bring  more  conflict  than  peace & disagree & disagree \\\hline
 religint & people  with  very  strong  religious  beliefs  are  often  too  intolerant  of  others & disagree & agree \\\hline
 reliten & would  you  call  yourself  a  strong  religious  person & strong & strong \\\hline
 shotgun & own  a  shotgun & no & no \\\hline
 spkmil & militarists  allowed  to  make  a  speech  in  your  community & allowed & allowed \\\hline
\hline\end{tabular}

%% file: Figures/recon20160.tex
\begin{tabular}{R{.5in}L{3in}R{1.2in}L{1.2in}}\hline
 item & description & true & reconstructed \\\hline
 abdefect & abortion  should  be  legal  if  there  is  a  strong  chance  of  serious  defect  in  baby & yes & yes \\\hline
 abhlth & abortion  should  be  legal  if  mother's  own  health  is  seriously  endangered  by  the  pregnancy & yes & yes \\\hline
 abnomore & abortion  legal  if  mother  does  not  want  any  more  children & yes & yes \\\hline
abpoor& abortion  should  be  legal  if    family  has  a  very  low  income  and  cannot  afford  any  more  children & yes & yes \\\hline
 abrape & abortion  should  be  legal  if  mother  pregnant  by  rape & yes & yes \\\hline
 bible & the  bible  is  the  actual  word  of  god  and  is  to  be  taken  literally  or  is  a  book  of  fables & inspired  word & word  of  god \\\hline
grass&   use  of  marijuana  should  be  made  legal & legal & not  legal \\\hline
 gunlaw &   require  a  person  to  obtain  a  police  permit  before  he  or  she  could  buy  a  gun &favor&favor\\\hline
 libcom & communist  books  allowed  in  your  public  library & not  remove & not  remove \\\hline
 libhomo & book  in  favor  of  homosexuality  allowed  in  public  library & not  remove & not  remove \\\hline
 libmil & allow  militarists  book  in  library & not  remove & not  remove \\\hline
 libmslm & allow  anti-american  muslim  clergymen's  books  in  library & not  remove & remove \\\hline
 owngun & have  in  your  home  any  guns  or  revolvers & yes & no \\\hline
 polabuse & policeman  can  strike  a  citizen  who  says  vulgar  and  obscene  things  to  the  policeman & no & no \\\hline
 rowngun & own  a  gun & yes & yes \\\hline
 shotgun & own  a  shotgun & no & no \\\hline
spkcom& communist  allowed  to  make  a  speech  in  your  community & allowed & allowed \\\hline
 spkmil & militarists  allowed  to  make  a  speech  in  your  community & allowed & allowed \\\hline
\hline\end{tabular}

%% file: Figures/recon20080.tex
\begin{tabular}{R{.5in}L{3in}R{1.2in}L{1.2in}}\hline
 item & description & true & reconstructed \\\hline
 abdefctw & abortion  is  wrong  if  there  is  a  strong  chance  of  serious  defect  in  the  baby & always  wrong & always  wrong \\\hline
 abhlth & abortion  should  be  legal  if  mother's  own  health  is  seriously  endangered  by  the  pregnancy & yes & yes \\\hline
 abnomore & abortion  legal  if  mother  does  not  want  any  more  children & no & no \\\hline
abpoor& abortion  should  be  legal  if    family  has  a  very  low  income  and  cannot  afford  any  more  children & no & no \\\hline
 absingle & abortion  should  be  legal  if  mother  is  not  married  and  does  not  want  to  marry  the  man & no & no \\\hline
 bible & the  bible  is  the  actual  word  of  god  and  is  to  be  taken  literally  or  is  a  book  of  fables & word  of  god & word  of  god \\\hline
 colcom & communist  allowed  to  teach  in  a  college & not  fired & not  fired \\\hline
 colmil & militarists  be  allowed  to  teach  in  a  college  or  university & allowed & allowed \\\hline
 conlabor & confidence  in  organized  labor & only  some & only  some \\\hline
 godchnge & which  best  describes  your  beliefs  about  god & believe  now,  always  have & believe  now,  always  have \\\hline
grass&   use  of  marijuana  should  be  made  legal & not  legal & legal \\\hline
 gunlaw &   require  a  person  to  obtain  a  police  permit  before  he  or  she  could  buy  a  gun &favor& oppose \\\hline
 libcom & communist  books  allowed  in  your  public  library & remove & not  remove \\\hline
 libhomo & book  in  favor  of  homosexuality  allowed  in  public  library & not  remove & remove \\\hline
 libmil & allow  militarists  book  in  library & not  remove & not  remove \\\hline
 libmslm & allow  anti-american  muslim  clergymen's  books  in  library & not  remove & remove \\\hline
 polabuse & policeman  can  strike  a  citizen  who  says  vulgar  and  obscene  things  to  the  policeman & no & no \\\hline
pray& about  how  often  do  you  pray & several  times  a  day & several  times  a  day \\\hline
 prayfreq & about  how  often  do  you  pray & several  times  a  day & several  times  a  day \\\hline
 shotgun & own  a  shotgun & no & no \\\hline
spkcom& communist  allowed  to  make  a  speech  in  your  community & allowed & allowed \\\hline
 taxrich & describe  taxes  in  america  today & too  high & much  too  high \\\hline
\hline\end{tabular}

%% file: Figures/reconbad20082.tex
\begin{tabular}{R{.5in}L{3in}R{1.2in}L{1.2in}}\hline
 item & description & true & reconstructed \\\hline
 abany & abortion  should  be  legal  if  mother  wants  it  for  any  reason & yes & yes \\\hline
 abdefctw & abortion  is  wrong  if  there  is  a  strong  chance  of  serious  defect  in  the  baby & not  wrong  at  all & wrong  only  sometimes \\\hline
 abdefect & abortion  should  be  legal  if  there  is  a  strong  chance  of  serious  defect  in  baby & yes & yes \\\hline
 abnomore & abortion  legal  if  mother  does  not  want  any  more  children & yes & yes \\\hline
abpoor& abortion  should  be  legal  if    family  has  a  very  low  income  and  cannot  afford  any  more  children & yes & yes \\\hline
abpoorw& wrong  for  woman  to  get  abortion  if  low  income & always  wrong & almost  always  wrong \\\hline
 absingle & abortion  should  be  legal  if  mother  is  not  married  and  does  not  want  to  marry  the  man & yes & yes \\\hline
 bible & the  bible  is  the  actual  word  of  god  and  is  to  be  taken  literally  or  is  a  book  of  fables & inspired  word & inspired  word \\\hline
 colcom & communist  allowed  to  teach  in  a  college & not  fired & fired \\\hline
 colmil & militarists  be  allowed  to  teach  in  a  college  or  university & not  allowed & not  allowed \\\hline
comfort& practicing  a  religion  helps  people  to  gain  comfort  in  times  of  trouble  and  sorrow & strongly  agree & agree \\\hline
 conlabor & confidence  in  organized  labor & hardly  any & hardly  any \\\hline
grass&   use  of  marijuana  should  be  made  legal & not  legal & not  legal \\\hline
 libcom & communist  books  allowed  in  your  public  library & not  remove & not  remove \\\hline
 libmil & allow  militarists  book  in  library & remove & not  remove \\\hline
 owngun & have  in  your  home  any  guns  or  revolvers & no & yes \\\hline
 polabuse & policeman  can  strike  a  citizen  who  says  vulgar  and  obscene  things  to  the  policeman & no & yes \\\hline
pray& about  how  often  do  you  pray & lt  once  a  week & several  times  a  day \\\hline
 religint & people  with  very  strong  religious  beliefs  are  often  too  intolerant  of  others & agree & strongly  agree \\\hline
 reliten & would  you  call  yourself  a  strong  religious  person & not  very  strong & strong \\\hline
 shotgun & own  a  shotgun & no & yes \\\hline
spkcom& communist  allowed  to  make  a  speech  in  your  community & allowed & not  allowed \\\hline
 spkmil & militarists  allowed  to  make  a  speech  in  your  community & allowed & not  allowed \\\hline
 taxrich & describe  taxes  in  america  today & too  high & about  right \\\hline
\hline\end{tabular}

%% file: Figures/pres16polar.tex
\begin{tabular}{R{.5in}L{3.5in}R{.7in}L{.7in}L{.5in}}\hline
  index & description & less sexism/racism & more sexism/racism & type \\\hline
 \rowcolor{lightgray}  & & $\mu^\star$ & $\mu_\star$ &\\\hline
RACDIF1& Blacks  have  worse  jobs  income  etc  than  white  people  due  to  discrimination & yes & no & race \\\hline
RACDIF2& Because  most  Blacks  have  less  inborn  ability  to  learn & no & yes & race \\\hline
RACDIF4& Because  most  Blacks  just  donot  have  sufficient  motivation   & no & yes & race \\\hline
 natrace & govt  spending  on  improving  the  conditions  of  Blacks & too  little & too  much & race \\\hline
 colrac & Racists  allowed  to  teach  in  a  college  or  university & not  allowed & allowed & race \\\hline
affrmact& Oppose  affirmative  action & support  pref & oppose  pref & race \\\hline
wrkwayup& Blacks  should  work  their  way  up  without  special  favors & agree  strongly & disagree  strongly & race \\\hline
 librac & Book  written  by  racists  be  taken  out  of  your  public  library & remove & not  remove & race \\\hline
spkrac& Racists  allowed  to  speak  in  community  speeches & not  allowed & allowed & race \\\hline
  marblk & Comfortable  having  a  close  relative  marry  a  black  person &favor& oppose & race \\\hline
  \rowcolor{lightgray}  & &  $\nu^\star$ & $\nu_\star$ & \\\hline
 fepol & Most  men  are  better  suited  emotionally  for  politics  than  are  most  women & disagree & agree & gender \\\hline
 fechld & A  working  mother  can  establish  just  as  warm  and  secure  a  relationship  with  her  children & agree & disagree & gender \\\hline
 fepresch & A  preschool  child  is  likely  to  suffer  if  his  or  her  mother  works & disagree & agree & gender \\\hline
 fejobaff & Preferential  hiring  of  women &for& against & gender \\\hline
 discaffm & Now  equally  or  less  qualified  woman  gets  job  or  promotion  instead  of  man & very  unlikely & very  likely & gender \\\hline
 fehire & Should  hire  and  promote  women & agree & disagree & gender \\\hline
 hubbywrk & A  husband  should  earn  money  and    a  wife  should  look  after  family & disagree & agree & gender \\\hline
 meovrwrk & Family  life  often  suffers  because  men  concentrate  too  much  on  their  work & agree & disagree & gender \\\hline
 abany & Abortion  ok  for  any  reason & yes & no & gender \\\hline
 fefam & Man  should  be  the  achiever  outside  while  woman  takes  care  of  family & disagree & agree & gender \\\hline
\hline\end{tabular}